\documentclass[sigconf, nonacm]{acmart}
\newcommand\vldbdoi{XX.XX/XXX.XX}
\newcommand\vldbpages{XXX-XXX}
\newcommand\vldbvolume{14}
\newcommand\vldbissue{1}
\newcommand\vldbyear{2020}
\newcommand\vldbauthors{\authors}
\newcommand\vldbtitle{\shorttitle} 
\newcommand\vldbavailabilityurl{URL_TO_YOUR_ARTIFACTS}
\newcommand\vldbpagestyle{plain}

\usepackage{xspace}
\usepackage{xparse}
\usepackage{stackrel}
\usepackage{mathtools}
\usepackage{amsthm}
\usepackage[english]{babel}
\usepackage{enumitem}
\usepackage{xcolor}
\usepackage{array}
\usepackage{float}
\usepackage{tikz}
\usetikzlibrary{arrows}
\usetikzlibrary{patterns}
\usepackage{pstricks}
\usepackage{wrapfig}
\usepackage[utf8]{inputenc}
\usepackage{pgfplots}
\usepackage{booktabs}
\usepackage{expl3}
\usepackage{collcell}
\usepackage{hyperref}
\usepackage{xurl}
\usepackage{graphicx}
\usepackage{multirow}
\usepackage{subcaption}
\usepackage{framed}
\usepackage{verbatim}
\usepackage{mdframed}
\usepackage{algorithm}
\usepackage{algpseudocodex}
\algblock{Input}{EndInput}
\algnotext{EndInput}
\usepackage{etoolbox}
\usepackage{makecell}
\usepackage[operators,sets]{cryptocode}
\createprocedureblock{game}{}{}{}{}
\createpseudocodeblock{pcb}{center , boxed, space=0.2cm}{}{}{}
\def\checkmark{\tikz\fill[scale=0.4](0,.35) -- (.25,0) -- (1,.7) -- (.25,.15) -- cycle;} 
\mdfsetup{frametitlealignment=\center}
\algblock{Output}{EndOutput}
\algnotext{EndOutput}
\usepackage{xifthen}
\usepackage{xcolor}
\usepackage{pifont}
\newcommand{\cmark}{\ding{51}}%
\newcommand{\xmark}{\ding{55}}%

\newif\ifpreprint\preprinttrue   
\newif\ifsummary\summarytrue

\newif\ifhighlight
\newif\ifhighlightTwo
\newcommand{\rev}[1]{%
  \ifhighlight
    {\color{blue}#1}%
  \else
    #1%
  \fi
}\highlightfalse

\newcommand{\revTwo}[1]{%
  \ifpreprint 
    #1
  \else
  \ifhighlightTwo
    {\color{blue}#1}%
  \else
    #1%
  \fi
  \fi
}\highlightTwotrue

\newcommand{\revproofs}[1]{%
  \ifhighlight
    {\color{red}#1}%
  \else
    #1%
  \fi
}

\newcommand{\codeRepo}{\url{https://doi.org/10.5281/zenodo.25337609}}
\newcommand{\weave}{\textsc{weave}\xspace}
\newcommand{\sys}{\textsc{Rya}\xspace}

\usepackage{filecontents}

\theoremstyle{remark}
\newtheorem{remark}{Remark}[section]
\newcommand{\paraspace}{\vspace{1pt}}

\newcommand{\secref}[1]{\mbox{Sec.~\ref{#1}}\xspace}

\newcommand{\figref}[1]{\mbox{Fig.~\ref{#1}}\xspace}
\newcommand{\figsref}[2]{\mbox{Figs.~\ref{#1}--\ref{#2}}\xspace}

\newcommand{\tblref}[1]{\mbox{Table~\ref{#1}}\xspace}

\newcommand{\dfnref}[1]{\mbox{Def~\ref{#1}}\xspace}

\newcommand{\thmref}[1]{\mbox{Thm.~\ref{#1}}\xspace}

\newcommand{\algoref}[1]{\mbox{Alg.~\ref{#1}}\xspace}

\NewDocumentCommand{\weeLabel}{o}{\textsf{wee\IfNoValueF{#1}{-{#1}}}\xspace}

\newcounter{ctr}

\newcommand{\adversary}{\ensuremath{\mathcal{A}}\xspace}

\newcommand{\algComment}[1]{\Comment{#1}\xspace}
\newtheorem*{theorem*}{Theorem}

\newtheorem{theorem}{Theorem}[section]

{\list{}{\leftmargin=0.1in\rightmargin=0.2in}\item[] \em}%
{\endlist}

\newenvironment{proofsketch}
  {\par\noindent\textsl{Proof sketch.}\enspace\ignorespaces}
{\unskip\nobreak\hfil\penalty50\hskip1em\null\nobreak\hfil\qedsymbol
   \parfillskip=0pt\finalhyphendemerits=0\par\ignorespacesafterend}

\newcommand{\myparagraph}[1]{\paraspace\noindent\underline{#1}:\xspace} 
\newcommand{\myparagraphnospace}[1]{\noindent\underline{#1}:\xspace} %

\newcommand{\enumListStart}{\begin{enumerate}[leftmargin=1.5em,nosep]}
\newcommand{\enumListStartResume}{\begin{enumerate}[resume]}
\newcommand{\enumListEnd}{\end{enumerate}}
\newcommand{\itemListStart}{\begin{itemize}[leftmargin=1.5em,nosep]}
	\newcommand{\itemListEnd}{\end{itemize}}

\newcounter{note}[section]

\newcommand{\notecolor}{blue}
\renewcommand{\thenote}{\thesection.\arabic{note}}

\newcommand{\ac}[1]{\refstepcounter{note}{\bf \textcolor{red}{$\ll$AC~\thenote: {\sf 
#1}$\gg$}}}
\newcommand{\xw}[1]{\refstepcounter{note}{\bf \textcolor{\notecolor}{$\ll$XW~\thenote: {\sf
#1}$\gg$}}}

\newcommand{\prob}[1]{\ensuremath{\mathbb{P}\left [#1 \right]}\xspace}

\newcommand{\setNotation}[1]{\ensuremath{\expandafter\mathcal{#1}}\xspace}
\newcommand{\rvNotation}[1]{\ensuremath{\expandafter\varmathbb{#1}}\xspace}
\newcommand{\fnNotation}[1]{\ensuremath{\expandafter\MakeLowercase{#1}}\xspace}
\newcommand{\algNotation}[1]{\ensuremath{\expandafter\mathtt{\MakeUppercase{#1}
}}\xspace}
\newcommand{\constNotation}[1]{\ensuremath{\expandafter\mathsf{#1}}\xspace}
\newcommand{\polyNotation}[1]{\ensuremath{\expandafter\MakeLowercase{#1}
}\xspace}
\newcommand{\vecNotation}[1]{\ensuremath{\expandafter\vec{#1}}\xspace}
\newcommand{\tru}{\ensuremath{\mathsf{TRUE}}\xspace}
\newcommand{\fals}{\ensuremath{\mathsf{FALSE}}\xspace}

\newcommand{\genericSet}{\ensuremath{\setNotation{S}}\xspace}

\newcommand{\setSize}[1]{\ensuremath{\left |{#1} \right |}\xspace}

\newcommand{\nats}[1]{\ensuremath{[{#1}]}\xspace}

\newcommand{\cset}[3]{\ensuremath{#1\{}{#2}\ensuremath{\;#1|} \ifmmode{\;}\fi {#3}\ensuremath{#1\}}\xspace}
\newcommand{\cprob}[3]{\ensuremath{\mathbb{P}#1(}{#2}\ensuremath{\;#1|} \ifmmode{\;}\fi {#3}\ensuremath{#1)}\xspace}
\newcommand{\cexpv}[3]{\ensuremath{\mathbb{E}#1(}{#2}\ensuremath{\;#1|} \ifmmode{\;}\fi {#3}\ensuremath{#1)}\xspace}

\newcommand{\assign}{\ensuremath{:=}\xspace}

\newcommand{\bigO}[1]{\ensuremath{\mathsf{O}\mathopen{}\left(#1\right)\mathclose{}}}
\newcommand{\smallO}[1]{\ensuremath{\mathsf{o}\mathopen{}\left(#1\right)\mathclose{}}}

\newcommand{\polyfn}{\ensuremath{\mathbf{poly}}\xspace}

\newcommand{\reducer}[1]{\ensuremath{R_{#1}}\xspace}
\newcommand{\mapper}[1]{\ensuremath{M_{#1}}\xspace}
\newcommand{\weaver}[1]{\ensuremath{W_{#1}}\xspace}

\newcommand{\binCntLabel}{\ensuremath{\textsc{cnt}}\xspace}
\newcommand{\binKeyLabel}{\ensuremath{\textsc{label}}\xspace}
\newcommand{\binItemLabel}{\ensuremath{\textsc{key}}\xspace}

\newcommand{\genericKey}{\ensuremath{K}\xspace}
\newcommand{\weaveMapperDistLabel}{\textbf{T1}\xspace}
\newcommand{\weaveHistogramLabel}{\textbf{T2}\xspace}
\newcommand{\weaveReducedDistLabel}{\textbf{T3}\xspace}

\newcommand{\challengeHistogramLabel}{\textbf{RQ-1}\xspace}
\newcommand{\challengeReducedDistLabel}{\textbf{RQ-2}\xspace}

\newcommand{\mapReduce}{\textsf{MapReduce}\xspace}

\newcommand{\randBinCount}{\ensuremath{z}\xspace}
\newcommand{\numLevels}{\ensuremath{\ell}\xspace}
\newcommand{\reverseLex}{\ensuremath{\mathsf{RevLex}}\xspace}

\newcommand{\numKeys}{\ensuremath{k}\xspace}
\newcommand{\numReducers}{\ensuremath{r}\xspace}
\newcommand{\numWeaver}{\ensuremath{w}\xspace}
\newcommand{\numMapper}{\ensuremath{m}\xspace}
\newcommand{\numRecs}{\ensuremath{n}\xspace}
\newcommand{\numRecsPerWeaver}{\ensuremath{n_{w}}\xspace}
\NewDocumentCommand{\numRecsPerReducer}{g}{\ensuremath{n_{r}}\xspace}
\newcommand{\adjustedNumRecsPerReducer}{\ensuremath{\widetilde{n_{r}}}\xspace}

\newcommand{\secParam}{\ensuremath{\lambda}\xspace}
\newcommand{\prf}{\ensuremath{F}\xspace}

\newcommand{\prfKey}{\ensuremath{\kappa}\xspace}

\def\Access{\ensuremath{{\sf Access}}}
\newcommand{\compactAlg}{\ensuremath{\algNotation{ocompact}}\xspace}
\newcommand{\revCompactAlg}{\ensuremath{\algNotation{rocompact}}\xspace}
\newcommand{\labellingAlg}{\ensuremath{\algNotation{olabel}}\xspace}
\newcommand{\countingAlg}{\ensuremath{\algNotation{ocnt}}\xspace}
\newcommand{\sortingAlg}{\ensuremath{\algNotation{osort}}\xspace}

\newcommand{\histogramAlg}{\ensuremath{\algNotation{ohist}}\xspace}
\newcommand{\histogramAlgCount}{\ensuremath{\algNotation{ohist}^{\ast}}\xspace}
\newcommand{\binPackingAlg}{\ensuremath{\algNotation{obin}}\xspace}
\newcommand{\binandsumAlg}{\ensuremath{\algNotation{obinSum}}\xspace}
\newcommand{\aligningAlg}{\ensuremath{\algNotation{oalign}}\xspace}

\newcommand{\addToBinFn}{\ensuremath{\mathsf{AddToBin}}\xspace}
\newcommand{\allocationAlg}{\ensuremath{\algNotation{oalloc}}\xspace}

\newcommand{\sortCountAlg}{\textit{Sort-Count-Distribute}\xspace}
\newcommand{\sortAlignAlg}{\textit{Sort-Count-Align}\xspace}

\newcommand{\recordListPerWeaver}{\ensuremath{\setNotation{{L}}_{w}}\xspace}
\newcommand{\keyListPerWeaver}{\ensuremath{\setNotation{{K}}_{w}}\xspace}
\newcommand{\keyListPerWeaverPartition}[1]{\ensuremath{\setNotation{{K}}_{w}^{(#1)}}\xspace}

\newcommand{\partition}{\ensuremath{P}\xspace}
\newcommand{\genericList}{\ensuremath{\setNotation{L}}\xspace}
\newcommand{\genericListElmt}{\ensuremath{\ell}\xspace}
\newcommand{\genericBinLevel}{\ensuremath{\ell}\xspace}

\NewDocumentCommand{\srcBin}{g g}{\ensuremath{B_{s_{#1}}^{#2}}\xspace}
\NewDocumentCommand{\destBin}{g g}{\ensuremath{B_{t_{#1}}^{#2}}\xspace}

\NewDocumentCommand{\binn}{g g}{\ensuremath{B_{#1}\IfValueT{#2}{^{#2}}}\xspace}

\newcommand{\intKeySet}{\ensuremath{\setNotation{K}}\xspace}
\newcommand{\localHist}{\ensuremath{\hat{H}}\xspace}
\newcommand{\globalHist}{\ensuremath{H}\xspace}
\newcommand{\map}{\textsc{Map}\xspace}
\newcommand{\kvBin}[1]{\ensuremath{\partition_{#1}}\xspace}
\newcommand{\reducerRecCtr}[1]{\mathsf{Ctr}_{#1}\xspace}

\newcommand{\dummy}{\ensuremath{\mathsf{dummy}}\xspace}

\newcommand{\genericItem}{\ensuremath{item}\xspace}
\newcommand{\dummyCtrArr}{\ensuremath{\mathsf{D\_Arr}}\xspace}

\newcommand{\inputArray}{\ensuremath{\mathsf{InArr}}\xspace}
\newcommand{\outputArray}{\ensuremath{\mathsf{OutArr}}\xspace}

\newcommand{\outLocationArray}[1]{\ensuremath{\mathsf{Loc}[#1]}\xspace}

\newcommand{\setIdx}{\ensuremath{i}\xspace}

\newcommand{\weaverIdx}{\ensuremath{y}\xspace}
\newcommand{\reducerIdx}{\ensuremath{z}\xspace}
\newcommand{\keyIdx}{\ensuremath{\ell}}

\newcommand{\binningCost}{\ensuremath{C_{\mathsf{bin}}}\xspace}
\newcommand{\compactionCost}{\ensuremath{C_{\mathsf{compact}}}\xspace}
\newcommand{\sortingCost}{\ensuremath{C_{\mathsf{sort}}}\xspace}

\newcommand{\scalingConst}{\ensuremath{\alpha}\xspace}

\newcommand{\expansionFactor}{\ensuremath{\mathsf{expf}}\xspace}

\newcommand{\memoryTranscript}{\ensuremath{\mathcal{M}}\xspace}
\newcommand{\networkTranscript}{\ensuremath{\mathcal{N}}\xspace}
\newcommand{\timing}{\ensuremath{\mathcal{T}}\xspace}
\newcommand{\cappx}{\stackrel{c}{\approx}}
\newcommand{\simulator}{\ensuremath{\mathsf{Sim}}\xspace}
\newcommand{\mrProtocol}{\ensuremath{\Pi_{\mathsf{MR}}}\xspace}

\NewDocumentCommand{\intKey}{g}{
\IfNoValueTF{#1}
{\ensuremath{K}\xspace}
{\ensuremath{K_{#1}}\xspace}
}

\newcommand{\reduce}{\textsc{Reduce}\xspace}

\newcommand{\cntArray}{\ensuremath{\mathsf{CntArr}}\xspace}
\newcommand{\keyCounter}{\ensuremath{cnt}\xspace}
\newcommand{\isReal}{\mathsf{isReal}\xspace}
\newcommand{\genericVal}{\ensuremath{V}\xspace}
\newcommand{\genericLoc}{\ensuremath{Loc}\xspace}

\newcommand{\realCntArray}{\ensuremath{\mathsf{RealCnt}\xspace}}
\newcommand{\reducerKeySet}[1]{\mathcal{I}_{#1}\xspace}
\newcommand{\commWeaverToReducer}{\ensuremath{C(\secParam)}\xspace}

\newcommand{\maxKey}{\ensuremath{\max_{\genericKey} \globalHist(\genericKey)}\xspace}
\newcommand{\maxKeyEstimate}{\ensuremath{\max_{\genericKey} \histogramEstimate(\genericKey)}\xspace}

\newcommand{\lastKeyArr}{\ensuremath{\mathsf{LastKey}}\xspace}
\NewDocumentCommand{\slackParam}{g}{\ensuremath{s\IfValueT{#1}{(#1)}}\xspace}
\NewDocumentCommand{\slackParamEst}{g}{\ensuremath{\widetilde{s\IfValueT{#1}{(#1)}}}\xspace}

\newcommand{\slack}{\ensuremath{\sqrt{\frac{4\secParam  \numRecsPerReducer}{\numWeaver}} + 2\secParam}\xspace}
\newcommand{\slackEst}{\ensuremath{\sqrt{\frac{4\secParam  \adjustedNumRecsPerReducer}{\numWeaver}} + 2\secParam}\xspace}
\newcommand{\commWeaverToReducerEst}{\ensuremath{\widetilde{C(\secParam)}}\xspace}
\newcommand{\reducerCapIncrease}{\ensuremath{\epsilon}\xspace}
\newcommand{\trueCount}{\ensuremath{T}\xspace}
\newcommand{\sampleCount}{\ensuremath{S}\xspace}

\newcommand{\totalCntAtWeaver}[1]{Q_{#1}^{(\mathsf{total})}\xspace}

\newcommand{\realCntFromWeaver}[2]{N_{#1,#2}^{(\mathsf{real})}\xspace}
\newcommand{\realCntAtReducer}[1]{N_{#1}^{(\mathsf{real})}\xspace}

\newcommand{\totalCntFromWeaver}[2]{N_{#1,#2}^{(\mathsf{total})}\xspace}

\begin{document}

\date{}

\title{\sys: Doubly Oblivious Distributed Data Analytics}


\author{Xiaoqi Liu}
\affiliation{%
  \institution{University of Illinois Chicago}
  \city{Chicago}
  \state{Illinois}
  \country{USA}
}
\email{xliu276@uic.edu}

\author{Xiaoguang Wang}
\affiliation{%
  \institution{University of Illinois Chicago}
  \city{Chicago}
  \state{Illinois}
  \country{USA}
}
\email{xgwang9@uic.edu}

\author{Anrin Chakraborti}
\affiliation{%
  \institution{University of Illinois Chicago}
  \city{Chicago}
  \state{Illinois}
  \country{USA}
  }
\email{anrin@uic.edu}

\begin{abstract}
Distributed data analytics over large databases is often outsourced to cloud services for scalability. When the cloud provider is untrusted, data analytics tasks are typically executed within trusted execution environments (TEEs) to preserve confidentiality. However, TEEs do not eliminate side-channel leakage, and sensitive information can still be inferred from observable network communication, memory access patterns, and timing behavior.

We present RYA, a framework for \emph{oblivious} distributed data analytics on TEE-enabled platforms. RYA is built on novel \emph{doubly oblivious} algorithms that preserve confidentiality against an adversary observing memory access patterns, network communication, and timing behavior. These algorithms are asymptotically optimal, cache efficient, and support thread-level parallelism. We integrate RYA with Apache Spark and evaluate it on a standard TEE platform. \sys scales gracefully to large datasets containing up to 1 billion records and only incurs a $1.3 - 2.6\times$ overhead compared to an insecure baseline that leaks information through memory access patterns and timing behavior. \sys outperforms the state-of-the-art designs with similar security guarantees with faster computation times and lower communication volumes, while also supporting a richer set of functionalities for non-associative workloads.

\end{abstract}

\maketitle

\setlength{\textfloatsep}{8pt plus 2pt minus 2pt}
\setlength{\intextsep}{8pt plus 2pt minus 2pt}
\setlength{\floatsep}{5pt plus 1pt minus 1pt}
\setlength{\dbltextfloatsep}{5pt plus 1pt minus 1pt}
\setlength{\dblfloatsep}{5pt plus 1pt minus 1pt}

\section{Introduction}

Cloud computing has transformed data analytics by providing massively scalable compute and storage resources. However, outsourcing computation to a public cloud introduces security risks as data and computations co-reside with untrusted applications on untrusted infrastructure. To mitigate these concerns, cloud providers now offer confidential computing capabilities on trusted execution environments (TEEs)~\cite{intel_sgx,amd_sev,intel_tdx}. TEEs provide strong isolation guarantees through hardware-backed encryption and cryptographic attestation, while protecting the confidentiality, integrity, and authenticity of user code and data.

TEE protections are especially valuable for distributed frameworks like \mapReduce~\cite{dean2008mapreduce,2016spark}, which often process sensitive data, e.g., to detect disease patterns or fraud, or to query protected databases~\cite{okcan2011theta,afrati2010join,blanas2010comparison,vernica2010efficient,yang2007mapreducemerge,yu2009distributed}.  When a \mapReduce task is outsourced to a TEE-enabled cloud, data stays encrypted in untrusted memory and is decrypted only inside the TEE. 
However, the cloud provider can still observe memory access patterns, network communication, and execution time, all serving as potential \emph{side-channels}.  



%
\citet{ohrimenko2015observing} first observed that even with TEE guarantees, \mapReduce leaks information through its communication patterns. This was formalized in \citet{soleimani2025weave} in the form of \emph{split-based} leakage and \emph{distribution-based leakage}~\cite{ohrimenko2015observing,soleimani2025weave}. Split-based leakage occurs when a reducer receives pairs from only a few mappers, while distribution-based leakage arises when records with the same key are allocated to the same reducer (e.g., to compute non-associative functions). To mitigate these information leaks, prior \emph{oblivious} \mapReduce protocols~\cite{ohrimenko2015observing,pires2017lightweight,dinh2015m2r,zheng2017opaque} randomly shuffle and distribute the data, so that the distribution looks uniform. \emph{This addresses both split-based and distribution-based leakage but only suffices for associative tasks}, because random distribution destroys correlations and violates job-specific key partitioning requirements.

\rev{For non-associative tasks, e.g., per-key medians, the values associated with a key must be co-located at the same worker. Since the key distribution may be highly skewed -- e.g., all values but one are associated with a single key --- a distribution that co-locates these values will leak information and cannot be accommodated by a uniform distribution.} \citet{soleimani2025weave} addressed this problem in \weave, a non-associative \emph{oblivious} \mapReduce framework for TEE-enabled environments.  \weave assumes a known upper bound on the number of values associated with the most popular key (empirically determined), and pads each reducer's communication with fake records to equalize traffic volumes, while ensuring that the values with the same key are assigned to the same reducer. 




%
\weave calculates the amount of fake traffic needed per reducer by computing important statistics about the data distribution prior to the work allocation. These computations are performed inside the TEE assuming that this memory is opaque to the untrusted host. However, the assumption is generally not true because TEEs leak information through memory access patterns and timing information~\cite{jauernig2020trusted,gotzfried2017cache}. Hardware/software co-designs~\cite{mckeen2013innovative,constable2023aex,oleksenko2018varys,liu2015ghostrider} mitigate the leakage but only for small TEE memory that does not scale to \mapReduce workloads. Instead, tailor-made \emph{doubly oblivious} algorithms, which stay oblivious \emph{even when adversaries observe access patterns inside the TEE}, have emerged as a more viable alternative to perform secure computations 
~\cite{tinoco2023enigmap,chamani2023graphos,zheng2025h2o2ram,ngai2024distributed,sasy2022fast,bhattacharjee2025vision,mavrogiannakis2025obliviator}.



This motivates the central question of the paper: \emph{Can we design efficient oblivious primitives for \mapReduce computation on TEEs that support non-associative reducer tasks, and mitigate information leakage through network communication patterns, memory access patterns and execution time?}

\myparagraph{Our contributions}
We propose \sys\footnote{\sys is an intricate technique used for fabric weaving.}, the first \emph{doubly oblivious} \mapReduce framework for TEEs that supports non-associative reducer tasks. Under our threat model, \textit{the TEE memory (including caches), network communication and storage are all untrusted, and the only trusted memory is provided by the on-chip registers.} Thus, the key design principle behind \sys is optimizing 
the secure computation primitives under minimal trusted memory assumptions, while ensuring that the overall system scales to large workloads. We highlight the salient features of the \sys design below:

%

\itemListStart

\item \sys leverages a novel doubly oblivious bin-and-sum protocol for computing the histogram \rev{\emph{when a public upper bound, $\numKeys$, is known for the number of \revTwo{distinct} intermediate keys}}, as is the case in many \mapReduce tasks, e.g., temporal studies, clustering, log analysis, etc. The time complexity of the protocol is $\bigO{\numRecs \log \numKeys}$, where $\numRecs$ is the number of key-value pairs. This is asymptotically faster than sorting-and-counting based approaches~\cite{zheng2017opaque,nayak2015graphsc,li2023soda} when $\numKeys$ is sublinear in $n$. \rev{When a public bound is not known, \sys employs the same mechanism but estimates the histogram from a smaller sampled set of key-value pairs~\cite{soleimani2025weave}}.




\item \sys leverages a novel doubly oblivious balanced allocation protocol that distributes \numRecs key-value pairs to \numReducers reducers, while ensuring that each reducer receives \emph{exactly} the same amount of pairs (real + fake) \emph{and} all the values for a key are mapped to the same reducer. The algorithm is extremely simple and uses a \emph{single} oblivious sort, in contrast to existing solutions that require multiple invocations, including those with stronger assumptions that do not support non-associative tasks~\cite{zheng2017opaque, li2023soda}.

\item \sys proposes new doubly oblivious versions of several reducer jobs which include median estimation, global sort and page rank, that concretely improve on existing approaches~\cite{zheng2017opaque}.
\itemListEnd

\sys only requires $\bigO{\numReducers}$ trusted memory, where $\numReducers$ is the number of workers, that is serviced by the on-chip registers. Furthermore, the protocols are optimized for better cache-utilization, ensuring faster compute times. The communication overheads are a constant factor ($\approx$ 3$\times$) over a native (insecure) \mapReduce implementation. 


\myparagraph{Evaluation}
\sys has been integrated with Apache Spark and evaluated on three real world datasets \emph{with up to 1 billion records}: i) the Enron Email dataset \cite{enron}, ii) the NY Taxi dataset \cite{nyc_taxi_2015}, and iii) the Pokec Network dataset \cite{Pokec}.
Across six complete \mapReduce jobs (histogram, global sort and median, per-key median, inverted index and page rank), \sys's execution time is up to $4.3\times$ faster than OPAQUE~\cite{zheng2017opaque}, which provides similar security guarantees, and remains within $1.3 - 2.6\times$ of the insecure \weave baseline.

\section{Related Work}
\label{sec:related}
%


%

\begin{table}[ht!]
\centering
\caption{\small Summary of oblivious distributed data analytics frameworks. Indicators imply whether the constructions remain secure when the adversary observes a specific information channel. Non-assoc. indicates that the construction supports non-associative tasks. The construction in \cite{ohrimenko2015observing} only supports non-associative tasks where the output does not enforce a global order, e.g., a global sort on keys.}
\footnotesize
\vspace{-5pt}
\begin{tabular}{|c|c|c|c|c|}
\hline
Construction & Comm.  & Memory  & Time & Non-assoc. \\ \hline
\weave~\cite{soleimani2025weave}   & \cmark   & \xmark   & \xmark & \cmark   \\ \hline
OPAQUE~\cite{zheng2017opaque}   & \cmark   & \cmark   & \cmark & \xmark   \\ \hline
\citet{ohrimenko2015observing} & \cmark & \xmark & \xmark & \textbf{?} \\
\hline
\textbf{This work}   & \cmark   & \cmark   & \cmark  & \cmark \\ \hline
\end{tabular}


\label{tab:example}
\end{table}

\myparagraph{Private data analytics}
Data analytics on TEE-enabled environments has received significant attention. Notable examples include privacy-preserving relational algebra~\cite{zheng2017opaque, eskandarian2017oblidb, mavrogiannakis2025obliviator,wang2025jodes,li2023soda,reichert2024menhir,krastnikov2020efficient}, trusted and oblivious query processing~\cite{bajaj2011trusteddb,arasu2014oblivious,chang2022practical,li2023flare}, and other related primitives~\cite{de2025covault,sasy2019oblivious}. \rev{\mapReduce is a widely used analytics framework that also has applications in relational databases, e.g., for realizing  joins~\cite{okcan2011theta,afrati2010join,blanas2010comparison,vernica2010efficient,yang2007mapreducemerge}, and distributed  aggregations~\cite{dean2008mapreduce,yu2009distributed}, and for query processing~\cite{Olston2008query,thusoo2009hive,chaiken2008scope,armbrust2015sparksql}. We refer the interested reader to \cite{anand2011mining} for formulations of relational algebra operations in \mapReduce.}



\citet{ohrimenko2015observing} observed that encrypted data movement among workers in a \mapReduce job leaks information. They proposed an oblivious shuffle to distribute workload and pad communication volumes. Several follow-up works~\cite{pires2017lightweight,dinh2015m2r} improve this design. OPAQUE~\cite{zheng2017opaque} extends this to oblivious relational operators, but assumes that the small TEE memory can be protected with \emph{oblivious memory} techniques ~\cite{liu2015ghostrider,costan2016sanctum}; unfortunately, these techniques require hardware modifications not available on commercial TEEs. The framework also does not support non-associative tasks.


Recently, \citet{soleimani2025weave} proposed \weave, where records with the same keys are mapped to the same reducer while padding the communication to each reducer. The algorithms in \weave hide leakage from communication patterns, but do not address leakage from other sources such as access patterns and timing information.



\myparagraph{Doubly oblivious algorithms}
Oblivious algorithms are employed to hide data access patterns on untrusted memory, e.g., a cloud server~\cite{goldreich1996software}; we refer the reader to a general survey for details, e.g.,~\cite{fletcher2016oblivious}. The performance limitations of oblivious algorithms can be mitigated by a server-side trusted execution environment (TEE). However, since TEE leaks information through access patterns, a new class of \emph{doubly oblivious} algorithms are used for secure computations with TEEs. Circuit ORAM~\cite{hubert2017circuit} and Oblix~\cite{mishra2018oblix} are two early constructions. Since then substantial work has designed doubly oblivious data structures~\cite{tinoco2023enigmap,chamani2023graphos,zheng2025h2o2ram} and algorithms~\cite{ngai2024distributed,sasy2022fast,bhattacharjee2025vision,mavrogiannakis2025obliviator}.    

\section{Preliminaries \& Background}

\subsection{MapReduce}
\label{sec:map_reduce}
\mapReduce~\cite{dean2008mapreduce} is a framework for analyzing large datasets on clusters. A job with \numMapper \emph{mappers} and \numReducers \emph{reducers} splits the input into block-sized segments~\cite{shvachko2010hadoop}. Each mapper applies \map to its splits, transforming input pairs $\{(k_i, v_i)\}$ into intermediate pairs $\{(k^{\ast}_j, v^{\ast}_j)\}$. The \emph{shuffle} phase assigns pairs to reducers by key, and each reducer applies \reduce to each key's values, producing a smaller output, e.g., aggregates or non-associative statistics.


\newcommand{\keyAssumption}{\emph{known key-bound assumption}\xspace}

\rev{
\myparagraph{Known key upper bound}
In many \mapReduce jobs an upper bound on the number of \revTwo{\emph{distinct}} intermediate keys produced by \map can be estimated \emph{a priori} from public information, \revTwo{and may be significantly smaller than the number of distinct records}. These jobs support the \keyAssumption. Some examples are:


\enumListStart
\item \textbf{Disease classification:} Epidemiological studies count condition prevalence using standardized ICD codes~\cite{who_icd11_2026} as keys.
\item \textbf{Log analysis:} Counting error types in application logs uses exception names, which are typically fewer than 100.
\item \textbf{Clustering:} In K-means~\cite{bodoia2016mapreduce}, mappers emit centroids as keys and points as values, and reducers recompute the centroids.
\item \textbf{Temporal statistics:} For temporal trends, e.g., median revenue ~\cite{nyc_taxi_2015}, the number of keys is bounded by the number of days.
\enumListEnd

In such cases, \sys exploits the publicly-known upper bound for a more optimal solution (\secref{sec:OHIST}); however, we stress that this is not a prerequisite, and \sys can also execute jobs without this information (see \secref{sec:sampling}). A demonstrative example with a real dataset (NY Taxi~\cite{nyc_taxi_2015}) containing 1 billion records (but a known bound of 265 keys) is also empirically validated in \secref{sec:eval}.
}

\subsection{Threat Model}
\label{sec:ThreatModel}
\sys is a secure \mapReduce framework where each worker has a trusted execution environment (TEE)~\cite{costan2016intel}. The software running inside the rich execution environment (REE) including the OS is untrusted. We assume that the adversary can observe i) memory access patterns across \emph{all} components of the memory hierarchy, including caches through side-channels~\cite{nilsson2020survey}, except for the on-chip registers, ii) network communication and iii) execution times of the different program components. Our threat model only considers passive adversaries, and excludes attacks where the adversary tries to alter TEE data for integrity violation, denial of service, etc.

\myparagraph{Trusted Execution Environment (TEE)}
A TEE executes sensitive code on an untrusted host while preserving the confidentiality and integrity of code and data. It uses trusted hardware to isolate execution from the REE, including the host OS. TEEs take the form of secure \emph{enclaves}~\cite{intel_sgx}, which encrypt part of host memory, or fully encrypted virtual machines~\cite{amd_sev,intel_tdx}, and support remote attestation of the software they run. We make the following assumptions:

\itemListStart
\item The TEE provides IND-CPA secure encryption: data in untrusted memory is always encrypted with fresh randomness.
\item The TEE supports oblivious primitives (e.g., comparison, assignment, data movement) within its small trusted on-chip memory. Since popular TEEs support these~\cite{ohrimenko2016Oblivious}, we assume \emph{all} operations within trusted memory are oblivious.
\itemListEnd

\subsection{Doubly Oblivious Algorithms}
\label{sec:background:doubly_oblivious}
%

An algorithm \algNotation{A} is data-oblivious if the memory access patterns produced by the algorithm do not reveal any information beyond the length of the access patterns. More formally, let $a$ and $b$ be two inputs to an algorithm \algNotation{A} that produce equal-length  memory access patterns,  $\Access(\algNotation{A}(a)) = (x_1, x_2, \ldots)$ and $\Access(\algNotation{A}(b)) = (y_1, y_2, \ldots)$, where  
each $x_i$ and $y_i$ is a ${\sf Read}(a_i)$ or a ${\sf Write}(a_i, d_i)$; here, $a_i \in [0, N)$ denotes the logical address of the block being read or written, and $d_i$ denotes a block of data being written.


The algorithm \algNotation{A} ensures memory obliviousness if 
\[
 \Access(\algNotation{A}(a)) ~~ \cappx ~~ \Access(\algNotation{A}(b))
\]
\rev{where $\cappx$ denotes computational indistinguishability. This implies that no probabilistic polynomial-time adversary can distinguish between any two distinct inputs to the algorithm $\algNotation{A}$ producing equal-length memory access sequences by observing the memory access patterns with non-negligible advantage over guessing.} 

Memory-oblivious algorithms assume a trusted client and an untrusted server, but on a TEE-enabled server, the client code runs inside the TEE, where adversaries can still observe access patterns to all but the on-chip memory. The client code must therefore also be oblivious, which makes the algorithm \emph{doubly oblivious}. 

\myparagraph{Sorting}
There are several existing doubly-oblivious algorithms for sorting. In \sys, we use bitonic sort~\cite{sasy2022fast}, which we refer to as $\sortingAlg$. Although asymptotically faster alternatives exist, e.g. \cite{asharov2020bucket}, bitonic sort empirically outperforms them for constant trusted storage. We denote the cost of sorting $n$ inputs with $\sortingCost \in \bigO{\numRecs \cdot \polyfn(\log \numRecs)}$.


\myparagraph{Compaction}
Compaction permutes an array of real and dummy records so that all real records precede the dummy records. Formally


\begin{definition}[Compaction]
\label{def:Compact}
Let $\inputArray$ be an array with $\numRecs$ items; $m \le \numRecs$ are real items and the rest are dummy. Let $R$ be the real items in their order in \inputArray. Compaction outputs $\outputArray$ with $\numRecs$ slots where $\outputArray[k]$ is the $k$-th item of $R$ for $k \in [1,m]$, and the rest of the slots are occupied by dummy items.

\end{definition}


Compaction can be performed obliviously (hiding $m$ and the locations of the real items) in $\bigO{\numRecs}$ time~\cite{Goodrich2011DataOblivious}, but Sasy et al.'s algorithm~\cite{sasy2022fast} (denoted as \compactAlg henceforth) is concretely faster; its time complexity is $\compactionCost \in \bigO{\numRecs \log \numRecs}$. \rev{
\compactAlg moves items to their final positions via pairwise swaps between indices $i, j \in [1, \numRecs]$: if the $k$-th real item is at position $i > k$, a sequence of swaps shifts it $i - k$ positions to the \emph{left}. \emph{The swap sequence (which pairs $(i,j)$ are touched, and in what order) is deterministic and depends only on the input size}. Each swap touches both locations to preserve obliviousness, and comparisons are performed in trusted memory. 
}

Since compaction is a permutation of the input array, inverting the permutation has the opposite effect: the \emph{dummy} items are interspersed with the real items. This is called \emph{reverse} compaction. 


\begin{definition}[Reverse compaction]
\label{def:ReverseCompact}
%

Let $\inputArray$ be an array with $n$ items out of which $m \le n$ are real items (rest are dummy).  Define an array indicating the final location of each real item $\outLocationArray{1}, \dots, \outLocationArray{n}$ where $\outLocationArray{i} \in [1, \numRecs]$ (the locations for dummy values are set to $\bot$). 
Then, reverse compaction creates an array $\outputArray$ of $\numRecs$ slots such that $\outputArray[\outLocationArray{i}] = \genericItem_i$ for $i \in [1,m]$, and all remaining slots contain dummy items.
\end{definition}

\rev{
Running an oblivious compaction's swaps in reverse order yields an oblivious reverse compaction~\cite{Goodrich2011DataOblivious,sasy2022fast}, which moves items \emph{right} instead of left. The real item at location $k$ in \inputArray moves right by its \emph{expansion factor} $\expansionFactor[k] = \outLocationArray{k} - k$, and the routing succeeds as long as the expansion factors of the real items are non-decreasing in $k$. We use the reverse compaction algorithm of \cite{sasy2022fast}, $\revCompactAlg(\inputArray, \expansionFactor)$, which has the same cost as \compactAlg. 
}


\rev{
\myparagraph{Alignment}
\sys leverages compaction for oblivious alignment in \secref{sec:OHIST}. Given an array containing both real and dummy items, alignment places each real item at a specified target location in the output array, and moves the dummy items to the remaining slots. 

\begin{definition}[Alignment]
\label{def:alignment}
Let $\langle \outLocationArray{1}, \genericVal_1 \rangle$ , $\ldots$,$\langle \outLocationArray{\numRecs}, \genericVal_\numRecs \rangle$ be an array of tuples with $m \le \numRecs$ real items, where $\outLocationArray{i} \in [1,\numRecs]$ for real items and $\outLocationArray{i} = \bot$ for dummies. Alignment outputs an array $\outputArray$ of $\numRecs$ slots with $\outputArray[\outLocationArray{j}] = \genericVal_j$ for every real item $j$, and dummies elsewhere.
\end{definition}



}

\newcommand{\counterValue}[1]{\ensuremath{\mathsf{Cnt}[#1]}\xspace}

\rev{
\myparagraph{Distributed aggregation}
\label{sec:background:oblivious_agg}
Group-by + aggregation computes for given key-value pairs $\{\langle \genericKey_i, \genericVal_i \rangle \}_{i \in [1, \numRecs]}$, distributed arbitrarily among $\numWeaver$ workers, an aggregate of the values per key; when all values are 1, the output is a global key histogram. The simplest approach increments per-key counters while scanning local partitions, e.g., in a hash map~\cite{soleimani2025weave}, and merges the local histograms. However, this is not oblivious because the access patterns reveal the number of times each counter is updated, and produce noticeable differences in execution time for different key distributions (see \secref{sec:e2e_benchmarks}).

A doubly-oblivious RAM~\cite{zheng2025h2o2ram,hubert2017circuit,talur2026sonic} mitigates this leakage but incurs prohibitive costs for large sets of key-value pairs~\cite{tinoco2023enigmap,mishra2018oblix}\footnote{\rev{E.g., a doubly-oblivious index~\cite{tinoco2023enigmap} based on circuit ORAM~\cite{hubert2017circuit} takes 31\,s to initialize for 1 million keys, and 7500\,s for 16 million updates, compared to 12\,s for our algorithm (\secref{sec:OHIST}); a faster ORAM design~\cite{zheng2025h2o2ram} will still cost more in total due to update time.}}.
Therefore, prior work has designed tailor-made solutions that include i) parallel oblivious prefix sum~\cite{nayak2015graphsc}, ii) OPAQUE's group-by aggregation~\cite{zheng2017opaque}, and iii) SODA's \sortCountAlg~\cite{li2023soda}. The first two need a distributed oblivious sort over all \numRecs records, featuring an $\bigO{\numRecs \cdot \polyfn(\log \numRecs)}$ computation cost. \cite{li2023soda} replaces the global sort with 2 local oblivious sorts at the workers~\cite[Alg. 2]{li2023soda} and saves communication, but features the same time complexity.
We design a faster solution in \secref{sec:OHIST} with cost $\bigO{\numRecs \cdot \polyfn(\log \numKeys)}$ that does not need to sort the set of key-value pairs when the number of keys $\numKeys$ is known and sublinear in \numRecs. We empirically validate this in \secref{sec:MicroBenchmark} for up to 1 million keys and 256 million records.}

\section{Overview}
\label{sec:Overview}
\sys builds on \weave~\cite{soleimani2025weave}, which obliviously distributes intermediate key-value pairs to reducers so that all pairs with the same key reach the same reducer. We first describe \weave in detail.

\myparagraph{\weave~\cite{soleimani2025weave}} Suppose $N$ records are arbitrarily distributed among $\numMapper$ mappers. Each mapper runs a local \map and produces a total of $\numRecs$ intermediate key-value pairs. For simplicity, we assume $\numRecs = N$ (no filtering by mappers); this does not affect correctness.

The key-value pairs are distributed uniformly among $\numWeaver$ \emph{weavers}. Let $\intKeySet$ be the set of keys, typically with $\setSize{\intKeySet} \in \smallO{\numRecs}$. \emph{For simplicity we assume that there is a global ordering on the keys in $[1,\setSize{\intKeySet}]$}\footnote{For non-numeric keys this can be achieved by hashing into the domain $[1,\setSize{\intKeySet}]$.}. The key distribution is unknown, but we assume that no key has more than $\numRecsPerReducer \assign \scalingConst\numRecs/\numReducers$ records, for a constant $\scalingConst > 1$ (discussed later), where $\numReducers$ is the number of reducers. This ensures that a single reducer accommodates all pairs for any key. More specifically,


\enumListStart
\item Each reducer receives roughly $ \numRecsPerReducer \assign \scalingConst  \times \frac{\numRecs}{\numReducers}$ key-value pairs.   
\item All key-value pairs corresponding to a specific key are sent to the same reducer, i.e., there cannot be two reducers that process key-value pairs that share the same key.
\item The total number of key-value pairs sent by a weaver to a reducer is independent of the key distribution. 
\enumListEnd

In more detail, \weave has the following steps:

\itemListStart
\item[\weaveMapperDistLabel] \textbf{Distribution of key-value pairs:} Each mapper randomly distributes the intermediate key-value pairs among $\numWeaver$ weavers


\item[\weaveHistogramLabel] \textbf{Global histogram:} The weavers jointly compute a global histogram of the key distribution; this is similar to the distributed aggregation tasks described in \secref{sec:background:doubly_oblivious}. Each weaver scans its set of key-value pairs, and updates a per-key counter to compute a local histogram. These histograms are broadcast to other weavers, who aggregate them into the global histogram $\globalHist$.

\item[\weaveReducedDistLabel] \textbf{Balanced allocation:} After obtaining the global histogram, the key-value pairs are allocated to the reducers using ``next-fit''.

\rev{
\enumListStart
\item Let $\genericSet \subseteq \intKeySet$ be a subset of contiguous keys and $\sum\limits_{\genericKey \in \genericSet} \globalHist(\genericKey) \le \numRecsPerReducer$ where $\globalHist(\genericKey)$ is 
the value corresponding to key $\genericKey$ in the global histogram $\globalHist$. Then, all values with keys in $\genericSet$ are mapped to the same bin $\kvBin{\reducerIdx}$ intended for reducer \reducer{\reducerIdx}.
\item The weavers pad $\kvBin{\reducerIdx}$ with $\numRecsPerReducer - \sum\limits_{\genericKey \in \genericSet} \globalHist(\genericKey)$ dummy key-value pairs \emph{in total} to equalize the load at each reducer. For $\reducer{\reducerIdx}$, the weavers jointly decide who sends the $i$-th dummy pair by rolling a $\numWeaver$-sided die, simulated using a pseudorandom function (PRF) evaluation $\bmod ~\numWeaver$ under a shared key\footnote{\rev{A PRF is a keyed function that produces outputs indistinguishable from random.}}. 
\item Each weaver $\weaver{\weaverIdx}$ sends to each reducer, $\reducer{\reducerIdx}$, $\totalCntFromWeaver{\weaverIdx}{\reducerIdx}$ key-value pairs, including both real and dummy (added in step (2)).
\enumListEnd
}

 
\itemListEnd

\rev{
\begin{remark}
\label{remark:weave_leak}
Overall, each weaver sends to each reducer 
(in expectation) $\totalCntFromWeaver{\weaverIdx}{\reducerIdx} \assign  \realCntFromWeaver{\weaverIdx}{\reducerIdx} +  1/\numWeaver \times \left(\numRecsPerReducer - \sum\limits_{\genericKey \in \genericSet} \globalHist(\genericKey)\right)$ key-value pairs, where $\realCntFromWeaver{\weaverIdx}{ \reducerIdx}$ denotes the number of real key-value pairs at weaver $\weaver{\weaverIdx}$ destined for reducer $\reducer{\reducerIdx}$ (after \weaveMapperDistLabel); the second term is due to the die rolls in Step 2. While in expectation $\totalCntFromWeaver{\weaverIdx}{\reducerIdx}$ is the same across all weaver-reducer pairs, the actual communication volume on every pairwise link varies in practice depending on the distribution from $\weaveMapperDistLabel$ and the outcome of the die rolls . $\weave$ treats the distribution from each step independently, and does not provide worst-case bounds for the joint distribution. We address this concern and provide a more rigorous security argument by modifying the allocation procedure in \sys, as detailed in \secref{sec:oblivious_allocation}.
\end{remark}
}

\noindent\underline{Value of scaling factor (\scalingConst):}
The constant $\scalingConst$ determines the amount of \emph{dummy} traffic \weave generates to equalize the load at each reducer. $\scalingConst$ is calculated from the maximum number of values associated with each intermediate key. \cite{soleimani2025weave} shows that $\scalingConst = 2$ is a reasonable assumption for most \mapReduce jobs. We treat \scalingConst as a tunable constant, and \sys's overall costs scale linearly in \scalingConst.

\subsection{Design Goals \& Challenges}
\label{sec:Motivation}
\sys adopts the high-level design of \weave, i.e., random distribution among weavers + histogram creation + balanced allocation, but redesigns all mechanisms to i) make them \emph{oblivious} against adversaries observing communication, memory access patterns and execution time, and ii) account for worst-case key distributions. 

\myparagraph{Motivation}
\rev{\weave assumes that all workers run inside TEEs isolated from the untrusted host. It targets Intel SGX and assumes that the access patterns within the Enclave Page Cache (EPC) can be protected by orthogonal solutions~\cite{mckeen2013innovative,constable2023aex,oleksenko2018varys}. Unfortunately, this assumption is too strong: i) none of these solutions are natively supported, and require hardware changes~\cite{constable2023aex} and/or incur severe overheads ~\cite{oleksenko2018varys,liu2015ghostrider}; ii) they do not generalize beyond specific attacks on SGX; and iii) execution time can still reveal information.

Without these mechanisms, we observe two types of leakage in \weave. \textbf{Access pattern leakage:} since \weave uses HashMaps for creating a histogram of keys, its memory footprint is highly correlated with the key distribution. Uniformly sampled keys from a large set cause scattered bucket probes, 
whereas skewed data with many repeated keys hits the same locations.  Moreover, these access differences translate directly into \textbf{execution-time based leakage} since skewed data resolves quickly through cache hits, while uniform data incurs repeated fetches and lookups (see \secref{sec:e2e_benchmarks}). 
}


\myparagraph{Key Insights}
\sys addresses these concerns through a more principled approach to memory obliviousness by designing new and efficient \emph{doubly oblivious} protocols. Our threat model assumes that the adversary can observe \emph{communication patterns, memory access patterns and execution time of all steps of the protocol}, modelling realistic root-privileged adversaries on untrusted remote clusters, e.g., public clouds. Importantly, this design is TEE-agnostic and can be deployed on commercially-available TEEs without relying on additional mechanisms or hardware modification, unlike \weave.


Before discussing the insights behind \sys, we discuss the steps that require obliviousness guarantees. First, \weaveMapperDistLabel randomly assigns key-value pairs to each weaver making it oblivious by design. Second, in \weaveHistogramLabel, \weave counts the number of values for each key by tracking and incrementing $\numKeys$ counters in the TEE memory. This results in both access pattern-based and timing-based leakages as discussed above. Thus, this step requires additional mechanisms for oblivious group-by + aggregation (see \secref{sec:background:doubly_oblivious}).

Finally, to realize \weaveReducedDistLabel, each weaver reads all the  key-value pairs assigned to it into the trusted memory, and tags them with the identity of a reducer. At this time, dummy pairs are also added.  An adversary observing the access patterns to the histogram and the list of key-value pairs automatically learns the number of dummy key-value pairs added and the key distribution.


%
Thus, we identify and address the following challenges in \sys:

\begin{itemize}[leftmargin = 2.5em,nosep]

\item[\challengeHistogramLabel] \emph{How do the weavers obliviously create a histogram of key counts from the key-value pairs in Step \weaveHistogramLabel when the trusted memory is not sufficient to track per-key counters?}

\item[\challengeReducedDistLabel] \emph{How do weavers obliviously assign key-value pairs to reducers in Step \weaveReducedDistLabel when the trusted memory available to each weaver is not sufficient to store the entire list of the key-value pairs?} 

\end{itemize}

\section{Design}
\label{sec:design}

\begin{figure}[t!]

\includegraphics[scale=0.165]{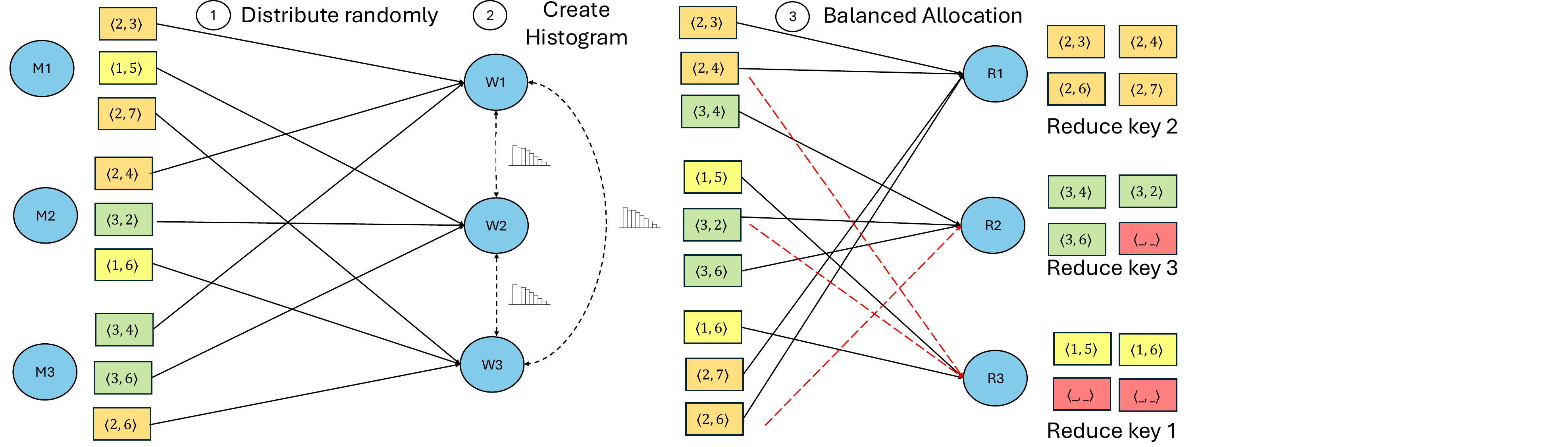}
\vspace{-10pt}
\caption{\small \sys overview. \textcircled{1} Mappers randomly distribute intermediate key-value pairs among the weavers. \textcircled{2} Weavers obliviously create a histogram of the keys. \textcircled{3} Weavers allocate key-value pairs to reducers while ensuring that all reducers receive \emph{exactly} the same number of key-value pairs, and pairs with the same keys are allocated to the same reducer. Dummy key-value pairs (marked in red) are added to balance the distribution. \textcircled{4} Reducers perform a non-associative reduce task and report results. \label{fig:sys_overview}}
\end{figure}

We formally present the design of \sys. A table of notations is provided in \tblref{tab:notation} and \figref{fig:sys_overview} shows the high level design.

\begin{table}[t!]
\footnotesize
\caption{Public Constants in \sys} \label{tab:notation}
\vspace{-5pt}
\begin{tabular}{|l|p{7cm}|}
	\hline
    $\numRecs$ & number of intermediate key-value pairs emitted by the mappers \\
	$\numWeaver$ & number of weavers \\
	$\numReducers$ & number of reducers \\
	$\numKeys$ & upper bound on the number of \revTwo{distinct} intermediate keys, if known\\
    $\scalingConst$ & scaling factor over the average bounding the number of values associated with the most popular key \emph{and} minimum reducer capacity  (\secref{sec:Overview})\\
	$\numRecsPerReducer$ & minimum reducer capacity to ensure that the next-fit strategy succeeds in allocation;  $\numRecsPerReducer \ge \frac{\scalingConst\numRecs}{\numReducers}$ (\cite[Theorem 3.2]{soleimani2025weave})\\
    
    $\secParam$ & a statistical security parameter for \sys \\
    \commWeaverToReducer & fixed-size padded communication from each weaver to each reducer in \sys ensuring that the job succeeds with probability $\ge 1 - 2^{-\secParam}$ (\secref{sec:oblivious_allocation})  \\
    
    \hline
\end{tabular}
\end{table}

\rev{
\subsubsection{Phase 1: Random Record Distribution }
\label{sec:record_distribution}
\sys randomly distributes key-value pairs to weavers (Step 1 in \figref{fig:sys_overview}). Each mapper rolls an independent $\numWeaver$-sided die by randomly sampling a number in $[1, \numWeaver]$ for each of its key-value pairs, and assigns that pair to the weaver indicated by the outcome of the die. Thus, each weaver receives roughly the same number of key-value pairs to process\footnote{\rev{\weave performs this distribution by computing the assigned weaver using a PRF under key $\prfKey$, $[\prf{\prfKey}(i) \bmod \numWeaver]$ for the $i$-th key-value pair, but we find that since the goal is only random distribution, the PRF computation is unnecessary unless the same job needs to be re-executed with the same key-value pair-to-weaver assignments.}}.
}

\subsection{Phase 2: Histogram Creation}
\label{sec:OHIST}
\begin{figure}
\centering
    \captionsetup{skip=3pt}
 \begin{subfigure}[b]{0.5\textwidth}
 \centering
        \includegraphics[scale=0.22]{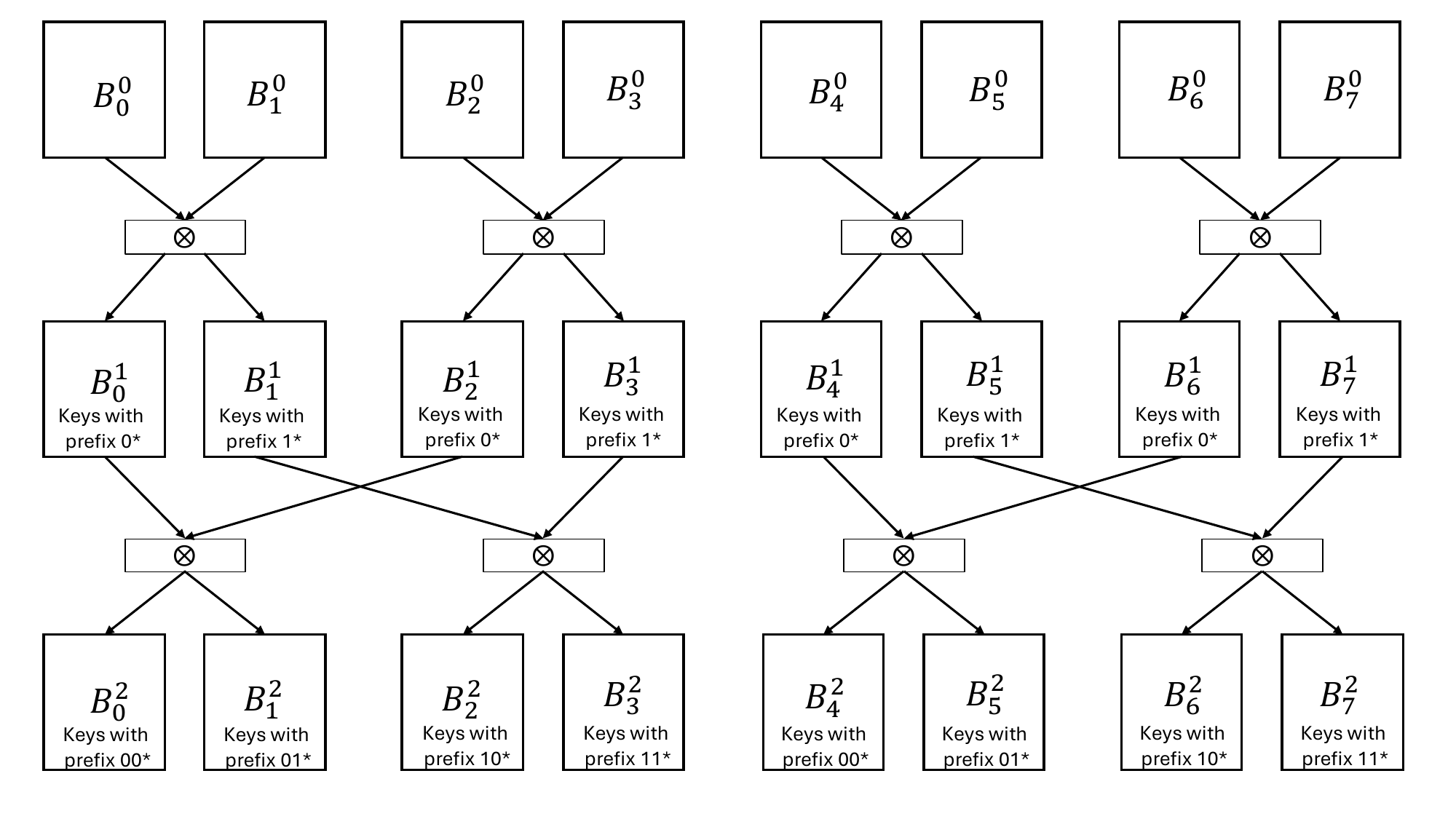}     
    \end{subfigure}
    \vspace{-10pt}
\caption{Oblivious binning circuit~\cite{asharov2020bucket}\label{fig:bucket_circuit}} 
\end{figure}

After receiving the key-value pairs from the mappers, the weavers create a histogram of keys (Step 2 in \figref{fig:sys_overview}). For this, we first solve \challengeHistogramLabel. 
We can use one of the sorting + counting based approaches described in \secref{sec:background:oblivious_agg},
but they all feature $\bigO{\numRecs\cdot \polyfn(\log \numRecs)}$ cost. We explore faster alternatives based on several key observations.  
\rev{
\enumListStart
\item[\textbf{O1}] For jobs that support the \keyAssumption (\secref{sec:map_reduce}) with number of \revTwo{distinct} keys $\numKeys << \numRecs$, we can design an asymptotically faster construction than sorting + counting. 
\item[\textbf{O2}] To make the process faster, we can calculate 
histograms over sub-divisions of the key-value pairs available at each weaver (leveraging associativity of counting), and aggregate them into the final histogram. This is more efficient, because if the protocol makes random accesses, they are mostly limited to the cache. 
\item[\textbf{O3}] Even if a task does not support the \keyAssumption, we can build an estimated histogram from a random subset of $\tilde{\numRecs} << \numRecs$ key-value pairs~\cite{soleimani2025weave}, and set $\numKeys \approx \tilde{\numRecs}$. This approach allows us to re-purpose the same asymptotically optimal construction (from \textbf{O1}) for the unknown key-bound setting.  
\enumListEnd
}

Based on these insights, we first propose a new doubly oblivious algorithm \histogramAlg for histogram creation with $\bigO{\numRecs\cdot \polyfn(\log \numKeys)}$ cost assuming that the upper bound on $\numKeys << \numRecs$ is public. Then, we show how to use it for the balanced allocation (\challengeReducedDistLabel) in \secref{sec:oblivious_allocation}. Finally, in \secref{sec:sampling}, we show how to adapt these schemes for the case when $\numKeys$ is not known \emph{a priori}, and/or cannot be revealed.  




\myparagraph{Intuition: oblivious bin-and-sum}
We first describe a strawman that bins key-value pairs by key~\cite{hubert2017circuit, ramachandran2021data} and then counts each bin. Consider the binning circuit in \figref{fig:bucket_circuit} that distributes $\numRecs$ pairs into $\numKeys$ bins so that each output bin holds all values with the same key, assuming $\numKeys$ is known \emph{a priori}. The pairs are distributed uniformly across level-0 bins $\binn{0}{0}, \dots, \binn{\numKeys - 1}{0}$ and tagged with destination bins, where \emph{items with the same key share a destination}. Level 1 routes items into $\binn{0}{1}, \dots, \binn{\numKeys - 1}{1}$ by the MSB (most significant bit) of their tags; e.g., $\binn{0}{1}$ holds the items in $\binn{0}{0} \cup \binn{1}{0}$ whose tag MSB is 0. This repeats for $\log \numKeys$ levels, and so the circuit has \rev{$\bigO{\numRecs \log \randBinCount \log\numKeys}$ time complexity}, where $\randBinCount$ is linear in the largest bin size~\cite{asharov2020bucket}. Since the key distribution is arbitrary, $\randBinCount \in \bigO{\numRecs}$ in the worst case. Moreover, with less than $\bigO{\randBinCount}$ trusted memory, bins must be processed obliviously, e.g., via oblivious sorting~\cite{asharov2020bucket,sasy2022fast}, adding further logarithmic factors.

Our key observation is that we can count at every step instead of \emph{after} binning. If every level-1 bin, e.g., $\binn{0}{1}$, held pairs with only \emph{one} key, it could only store their \emph{count}, as needed for the histogram. Similarly, if $\binn{0}{2}$ held only one key, it could store the sum of that key's counts from $\binn{0}{1}$ and $\binn{2}{1}$. By induction, the final-level bins hold the per-key counts. \emph{Since each bin stores a single count, it fits in trusted memory and can be processed obliviously} at no extra cost.

Unfortunately, assigning the same destination bin label to \emph{all} key-value pairs with the same key is not sufficient to ensure that only pairs with this key will exclusively cohabit any of the intermediate bins. For example, if the two key-value pairs in $\binn{0}{0}$ and $\binn{1}{0}$ have output bin labels $00\ast$ and $01\ast$ resp., where $\ast$ represents a wildcard binary string, then both these items will land in bin $\binn{0}^{1}$. Obviously, we cannot sum up the counts at bin $\binn{0}^{1}$, and instead we will need to store two different counters, one per key. Indeed, since $j$ bits can represent a maximum of $2^j$ unique labels, a bin at level $\numLevels - j$ may need to store $2^j$ unique counters in the worst case.

We show that by using a novel destination-bin labelling procedure, we can ensure that each intermediate bin will have \emph{at most} two key-value pairs with different keys, at any stage of the bin-packing algorithm. The destination bins at the final layer will have at most one item. Consequently, we will maintain two counters in each intermediate bin, and use them to store the per-key counts. 


\begin{figure}

 \begin{subfigure}[b]{0.45\textwidth}
         \includegraphics[scale=0.26]{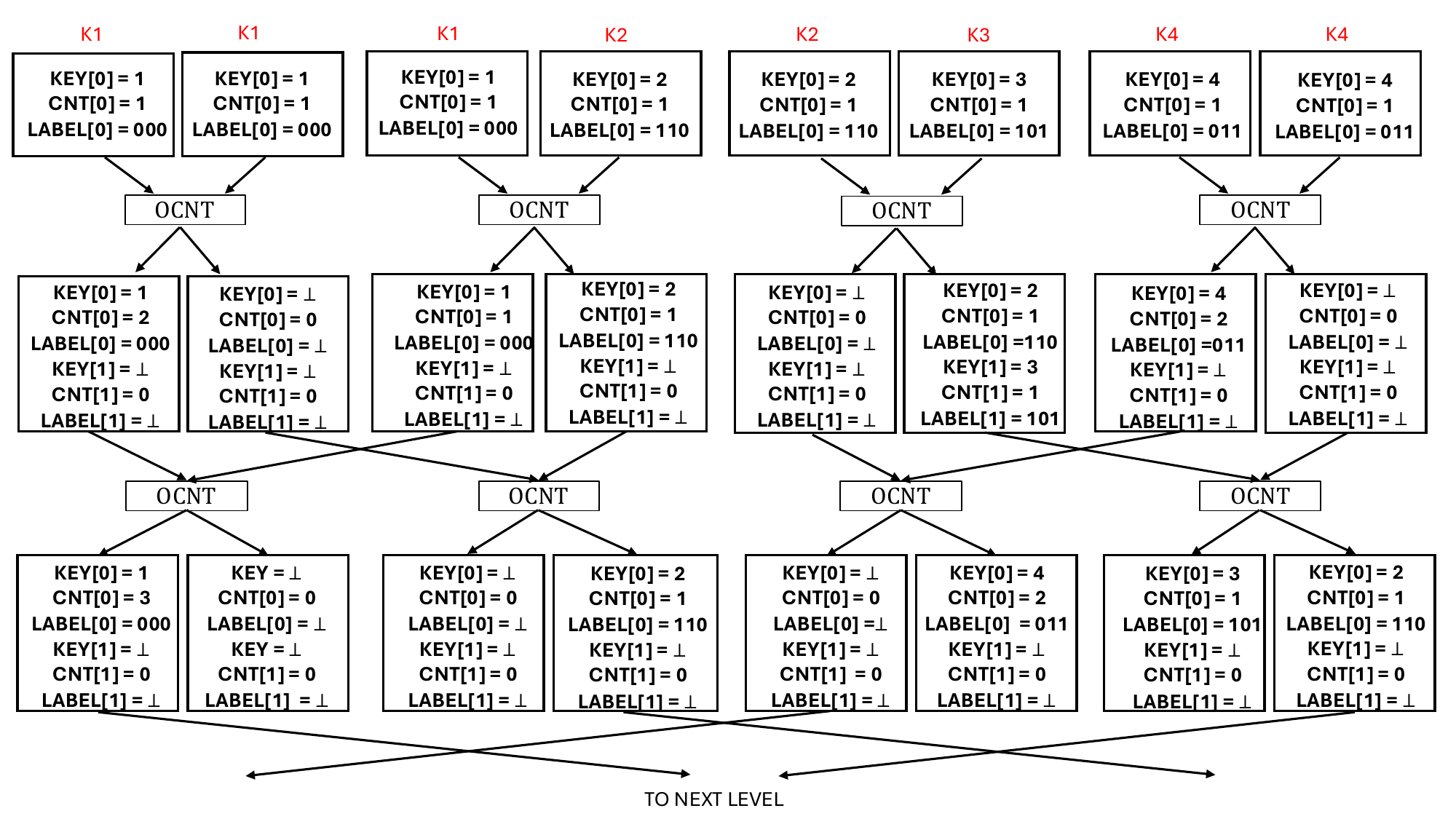}
        \caption{\binandsumAlg: Example of the oblivious bin-and-sum algorithm to compute the histogram of keys}
         \label{fig:example_sum}
    \end{subfigure}
    \begin{subfigure}[b]{0.45\textwidth}
       \includegraphics[scale=0.26]{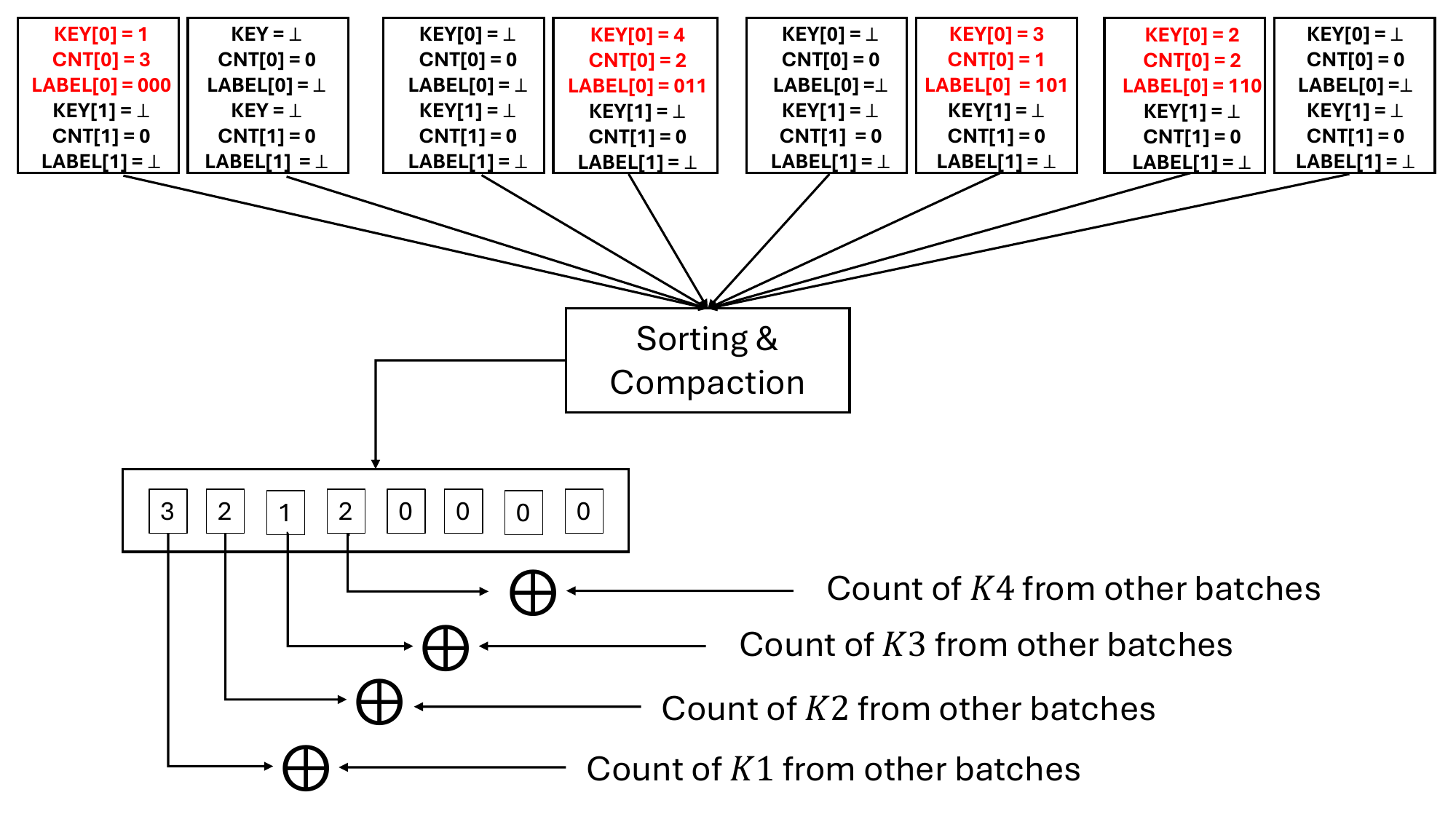} 
\vspace{-0.5cm}      
 \caption{\centering \aligningAlg: Creating histogram after bin-and-sum}
        \label{fig:bin_after_sum}
    \end{subfigure}
\caption{\centering \histogramAlg: Oblivious histogram creation algorithm \label{fig:histogram_alg}}

\end{figure}

\begin{algorithm}[th!]
\footnotesize
\caption{\labellingAlg: Bit-reversed lexicographical bin labelling}
\begin{algorithmic}[1]
\Require A list of  $\numKeys$ items $\genericList \assign \genericListElmt_{0}, \dots, \genericListElmt_{\numKeys-1}$  drawn arbitrarily from the set $\intKeySet$
\Ensure An associated label for each item in \genericList

\State \genericList \assign \sortingAlg(\genericList) \quad\algComment{obliviously sort the input list}
\State $\genericListElmt_{0}.\binKeyLabel \assign  \langle 0^{\log \numKeys} \rangle $ \quad\algComment{first item is assigned to first bin}
\For{$\setIdx \in \nats{1, \setSize{\genericList} - 1}$}
\If{$\genericListElmt_{i} = \genericListElmt_{i - 1}$} \quad\algComment{map same keys to the same output bin}
\State $\genericListElmt_{\setIdx}.\binKeyLabel \assign \genericListElmt_{\setIdx - 1}.\binKeyLabel $ 
\Else \quad\algComment{different keys are in different output bins}
\State $\genericListElmt_{\setIdx}.\binKeyLabel \assign \reverseLex(\setIdx)$
\EndIf
\EndFor
\State \Return \genericList
\end{algorithmic}
\label{alg:olabel}
\end{algorithm}

\myparagraph{$\labellingAlg$: Bit-reversed lexicographical bin labels} 
Our key idea is to leverage 
the bit-reversed lexicographical representation of bin indices to map key-value pairs to destination bin labels. In this representation, counting occurs with the least significant bit on the left, as compared to natural ordering, where the most significant bit is to the left and the least significant is to the right. For
example, counting in 3-bits, the number to follow 000 is not 001 but rather 100,
leading to the sequence of 3-bit-reversed number ordering as 000 (0), 100 (4),
010 (2), 110 (6), 001 (1), 101 (5), 011 (3), 111 (7) --- with the decimal value in parentheses. 
\rev{We denote bit-reversed lexicographic representation of $i$ using $\reverseLex(i)$, i.e., $\reverseLex(i) = b_0 b_1 \cdots b_{\log k-1}$ if the $(\log k)$-bit binary representation of $i$ is $b_{\log k-1}\cdots b_1 b_0$.}

We describe the bin-labelling procedure \labellingAlg in \algoref{alg:olabel}.
In short, the procedure first sorts the key-value pairs by their keys. Then, it performs a linear scan over the sorted list, and the \emph{first} item with a specific key is assigned the bin label equal to the bit-reversed lexicographical representation of the item's index in the list. All subsequent items with the same key are also assigned the same bin label. The process is repeated for all the items. 

Consider an example with a set of items sorted by their keys $\genericKey_1 (0), \genericKey_1 (1), \genericKey_1 (2), \genericKey_2 (3), \genericKey_2 (4), \genericKey_3 (5), \genericKey_4 (6), \genericKey_4 (7)$. The values in parentheses are the locations of the items in the sorted array. Using $\labellingAlg$, we first assign the label $000$ to the items with  $\genericKey_1$. Then, the first item with key $\genericKey_2$ appearing at index 3 in the sorted list is assigned the bin label $\reverseLex(3) = 110$. The following item with key $\genericKey_2$ is also assigned the same label. The single item with key $\genericKey_3$ is assigned the bin label $\reverseLex(5) = 101$, and the remaining two items with $\genericKey_4$ are assigned the bin label $\reverseLex(6) = 011$

\revproofs{
\begin{theorem}
\label{thm:bit_reversed}
The procedure $\labellingAlg$ labels $\numKeys$ key-value pairs with $\le \numKeys$ keys such that at most 2 items with distinct keys will land in the same bin at any level of the bin-packing circuit. 
\end{theorem}

\ifpreprint

\begin{proof}
Before presenting the proof, we highlight two straightforward observations about the bit-reversed lexicographical representation for $i, j \in [0, k - 1], i \neq j$. In the following, $\reverseLex(j)[d]$ denotes the $d$-th bit of the bit-reversed representation of $j$.
\begin{align}
& h = \max\{d : 2^d \mid (j - i)\} \implies  \reverseLex(i)[h] \neq \reverseLex(j)[h] \label{eq:revLex1} \\
& \forall h \in [0, d], \reverseLex(i)[h] = \reverseLex(j)[h] \implies |i - j| \ge 2^{d+1} \label{eq:revLex2}
\end{align}

Now, we define the terminology of a \emph{leading item} and \emph{trailing item}. Specifically, for a given key the leading item is the first item corresponding to the key that appears in sorted order and the trailing item is the last item corresponding to that key that appears in the sorted order. Similarly, we define leading index (trailing index resp.) as the index of the bin where the leading item (trailing item resp.) resides in level 0. 

Towards a contradiction, suppose that there is a bin in level $h$ with index $b^*$ that gets assigned $t > 2$ items with distinct keys during the bin-packing process. Let us define these items as $c_1, \dots, c_t$. To bound $t$, we trace these items back to level 0, where each bin holds exactly one item.
For some arbitrary $c_i \in c_1, \dots, c_t$, define the leading item corresponding to the key for $c_i$ as $c_{i}^{L}$ and the trailing item as $c_{i}^{T}$. Also, define the leading index and trailing index as $b_{i,0}^{L}$ and $b_{i,0}^{T}$ respectively, where the subscript $0$ refers to level 0.

Next, we determine which level-0 bins can send items to $b^*$, which we call its source bins. In the circuit (\figref{fig:bucket_circuit}), each bin at level $\ell + 1$ receives items from two bins at level $\ell$ whose source bins form two adjacent groups, so the group of source bins doubles at every level. Hence, the source bins of a bin at level $h$ are $2^h$ consecutive level-0 bins; e.g., the source bins of $B_5^1$ are $B_4^0$ and $B_5^0$, and those of $B_5^2$ are $B_4^0, \dots, B_7^0$. For $b^*$, we denote this group by
\begin{align}
R \assign [\floor{b^*/2^h} \times 2^h, (\floor{b^*/2^h} + 1) \times 2^{h} - 1] \label{eq:first_key}
\end{align}
with $\setSize{R} = 2^h$. Now, there are two cases: i) the leading index $b_{i,0}^{L} \notin R$, and ii) the leading index $b_{i,0}^{L} \in R$. 
The placement of the trailing index does not matter for the proof, but we can assert that $b_{i,0}^{T} \ge \floor{b^*/2^h} \times 2^h$, since otherwise $c_i$ cannot land in $b^*$ during the bin packing. Consider the two cases separately.

\smallskip\noindent\textbf{Case 1:} If  $b_{i,0}^{L} \notin R$, then for all $c_j \in c_1, \dots, c_t$ such that $c_j \neq c_i$, the corresponding leading index $b_{j,0}^{L} \in R$. If this was not the case, then the ranges $[b_{j,0}^{L}, b_{j,0}^{T}]$ and $[b_{i,0}^{L}, b_{i,0}^{T}]$ overlap, which is not possible because that would imply that the overlapping bins contain more than 1 item in level 0. 

Now, consider two distinct elements $c_j, c_m \in c_1, \dots, c_t$ other than $c_i$. Their leading indices are $b_{j,0}^{L}$ and $b_{m,0}^{L}$. As shown above, it must be that $b_{j,0}^{L}, b_{m,0}^{L} \in R$ and so  $|b_{j,0}^{L} - b_{m,0}^{L}| < \setSize{R} = 2^h$. Since $c_j$ and $c_m$ are in the same bin, their labels share the same $h$-bit prefix. But because $c_j$ and $c_m$ have the same labels as their corresponding leading elements, it must be that $c_{j}^{L}$ and $c_{m}^{L}$ share the same $h$-bit prefix. This implies $|b_{j,0}^{L} - b_{m,0}^{L}| \ge 2^h = \setSize{R}$ due to \eqref{eq:revLex2} with $d = h - 1$. This is a contradiction to the inequality we derived before. 
Therefore, we can assert that no two elements $c_j$ and $c_m$ with leading elements in bins within the range $R$ can co-exist in the same bin at level $h$. Since $c_i$ exists in the bin, there can be \emph{at most} 1 more element in bin $b^*$ where $c_j \in c_1, \dots, c_t$ such that $c_j \neq c_i$.

\smallskip\noindent\textbf{Case 2:} It is easy to see that if  $b_{i,0}^{L} \in R$, then this case is symmetric to the one above; we omit the description.

\end{proof}

\fi 
} 

\begin{algorithm}[t]
\footnotesize
\caption{\binandsumAlg: Oblivious bin-and-sum algorithm\label{alg:binandsum}}
\begin{algorithmic}[1]
\Require A list of  $\numKeys$ items with at most $\numKeys$ keys distributed into $\numKeys$ bins $\binn{0}{0}, \dots, \binn{\numKeys-1}{0}$
\Ensure Bins $\binn{0}{\log \numKeys}, \dots,  \binn{\numKeys-1}{\log \numKeys}$ with the total counts of items corresponding to each key in arbitrary order

\For{$\genericBinLevel \in 0, \dots, \log \numKeys - 1$}
\For{$j \in 0, \dots, \numKeys/2 - 1 $}
\State $j' \assign \lfloor j/2^{\genericBinLevel} \rfloor \times 2^\genericBinLevel$
\State $\binn{2j}{\genericBinLevel+1}, \binn{2j + 1}{\genericBinLevel+1} \assign \countingAlg(\binn{j + j'}{\genericBinLevel}, \binn{j + j' + 2^\genericBinLevel}{\genericBinLevel})$
\EndFor
\EndFor
\State \Return $\binn{0}{\log \numKeys}, \dots,  \binn{\numKeys-1}{\log \numKeys}$

\Statex
\Procedure{\countingAlg}{$\srcBin{0}{\genericBinLevel}, \srcBin{1}{\genericBinLevel}$}
\State Initialize bins $\destBin{0}{\genericBinLevel + 1}, \destBin{1}{\genericBinLevel + 1}$

\LComment{Add count of common key(s) to respective destination bins}
\For{$j, j' \in [0,1]: \srcBin{0}{\genericBinLevel}.\binItemLabel[j] = \srcBin{1}{\genericBinLevel}.\binItemLabel[j'] \neq \bot$}
\State Set $i \assign \srcBin{0}{\genericBinLevel}.\binKeyLabel[j][\genericBinLevel]$
\State $\addToBinFn(\destBin{i}{\genericBinLevel + 1}, \srcBin{0}{\genericBinLevel}.\binItemLabel[j], \srcBin{0}{\genericBinLevel}.\binCntLabel[j] + \srcBin{1}{\genericBinLevel}.\binCntLabel[j'], \srcBin{0}{\genericBinLevel}.\binKeyLabel[j])$ 
\EndFor

\LComment{Add count of non-common key(s) to respective destination bins}
\For{$j \in [0,1] ~\land \srcBin{0}{\genericBinLevel}.\binItemLabel[j] \notin \srcBin{1}{\genericBinLevel}.\binItemLabel \cup \{\bot\}$}
\State Set $i \assign \srcBin{0}{\genericBinLevel}.\binKeyLabel[j][\genericBinLevel]$
\State $\addToBinFn(\destBin{i}{\genericBinLevel + 1}, \srcBin{0}{\genericBinLevel}.\binItemLabel[j], \srcBin{0}{\genericBinLevel}.\binCntLabel[j], \srcBin{0}{\genericBinLevel}.\binKeyLabel[j])$ 
\EndFor
\For{$j \in [0,1] ~\land \srcBin{1}{\genericBinLevel}.\binItemLabel[j] \notin \srcBin{0}{\genericBinLevel}.\binItemLabel \cup \{\bot\}$}
\State Set $i \assign \srcBin{1}{\genericBinLevel}.\binKeyLabel[j][\genericBinLevel]$
\State $\addToBinFn(\destBin{i}{\genericBinLevel + 1}, \srcBin{1}{\genericBinLevel}.\binItemLabel[j], \srcBin{1}{\genericBinLevel}.\binCntLabel[j], \srcBin{1}{\genericBinLevel}.\binKeyLabel[j])$ 
\EndFor

\State \Return $\destBin{0}{\genericBinLevel + 1}, \destBin{1}{\genericBinLevel + 1}$
\EndProcedure

\Statex 
\Procedure{\addToBinFn}{$\binn{}, k, c, l$}
\State Set $i \in [0,1]$ as first value where $\binn{}.\binItemLabel[i] = \bot$
\State Set $\binn{}.\binItemLabel[i] \assign k, \binn{}.\binCntLabel[i] \assign c, \binn{}.\binKeyLabel[i] \assign l$ 
\EndProcedure

\end{algorithmic}
\end{algorithm}

\myparagraph{$\binandsumAlg$: Counting from binning}
To iteratively compute the per-key counts, each weaver in \sys distributes the key-value pairs into $\lceil \numRecsPerWeaver/\numKeys \rceil$ equal-sized batches, and then invokes the \binandsumAlg procedure (described in \algoref{alg:binandsum}) for each batch, after labelling the items with $\labellingAlg$. Essentially, \binandsumAlg  ``simulates'' the binning circuit but instead of storing the full key-value pairs in the bins, the key-counts are stored. Specifically, in each bin, we store three two-element arrays: 

\itemListStart
\item  \binItemLabel: tracking the keys of the key-value pairs in that bin
\item   \binKeyLabel: tracking the labels (obtained from \labellingAlg) of key-value pairs in that bin (at most 2)
\item \binCntLabel: tracking the count of the key-value pairs with the same keys encountered along the path to this bin
\itemListEnd

We use the procedure \countingAlg in \algoref{alg:binandsum} to iteratively compute values for each intermediate bin. In simple terms, \countingAlg reads the arrays from the two input bins $\srcBin{0}{\genericBinLevel}$ and  $\srcBin{1}{\genericBinLevel}$ at level \genericBinLevel of the bin-packing circuit. Then, it checks whether there is one (or more) keys common to both the bins. If so, it sets the count for that key (available from the \binCntLabel array) in the output bin $\destBin{i}{\genericBinLevel+1}$ equal to the sum of the counts corresponding to that key in $\srcBin{0}{\genericBinLevel}$ and  $\srcBin{1}{\genericBinLevel}$ . Otherwise, the count for each unique key in $\srcBin{0}{\genericBinLevel}.\binItemLabel \cup \srcBin{1}{\genericBinLevel}.\binItemLabel$ is copied to the respective output bins. Due to \thmref{thm:bit_reversed}, it is guaranteed that there can be at most two unique keys in each bin.

 \figref{fig:example_sum} demonstrates an example. The key-value pairs are assigned destination bin labels using the \labellingAlg procedure: items with the same keys are assigned the same destination bin; when a new key is encountered while scanning, its destination bin label is equal to the reverse-lexicographical representation of its location in the sorted sequence. During the binning process, the arrays in the bins are updated using \countingAlg: if the \binKeyLabel arrays in the two source bins have a common key, then the corresponding counts in their \binCntLabel arrays are summed and stored in the \binCntLabel array of the destination bin in the next level. The \binKeyLabel array of the destination bin is also updated with this key.

\begin{algorithm}[t]
\footnotesize
\caption{\aligningAlg: Oblivious unordered alignment \label{alg:align}}
\begin{algorithmic}[1]

\Require An array $\genericList \assign \{ \genericKey_i, \mathsf{count}(\genericKey_i) \}$ with arbitrary placement of $\numKeys$ (in total) real and dummy items and their corresponding counts  
\Ensure An array sorted by the keys
\State $\genericList \assign \sortingAlg(\genericList)$ \Comment{sort based on key, place dummy items at the end}
\For{$i \in 1, \dots, \numKeys$}
\If{$\genericList[i] = \langle \genericKey_j, \dots, \rangle$} \Comment{Define shifts for reverse compaction}
\State $\mathsf{expf}[i] \assign j-i$ \Comment{expansion factor}
\Else
\State $\mathsf{expf}[i] \assign \bot$ \Comment{dummy items have no target}
\EndIf
\EndFor
\State $\genericList^{\ast} \assign \revCompactAlg(\genericList, \expansionFactor)$ \algComment{Reverse compact, push reals by shifts (Def.~\ref{def:ReverseCompact})}
\For{$i \in [1, \numKeys]$}
\If{$\genericList^{\ast}[i]$ is a dummy item}
\State $\mathsf{ret}[i] \assign \langle \genericKey_i, 0 \rangle$ 
\Else
\State $\mathsf{ret}[i] \assign \genericList^{\ast}[i]$ 
\EndIf
\EndFor
\State \Return $\mathsf{ret}$

\end{algorithmic}
\end{algorithm}

\myparagraph{$\aligningAlg$: Aligning key count values}
After the bin-and-sum procedure concludes, the key counts are available in the final level bins, \emph{but not in the correct order}. Specifically, the location of the count of each key in the final level bins depends on the key distribution. For example, the count for $\genericKey = 2$ in \figref{fig:example_sum} will be placed in the output bin with label $\reverseLex(3)$ since there are exactly $3$ items with $\genericKey < 2$. In general, due to \labellingAlg, the output bin for $\genericKey = i$ will be $\reverseLex(\sum\limits_{j = 1}^{i-1} \setSize{\genericKey_j})$, which will reveal the key distribution. 


Thus, the final step of the histogram calculation places the count for key $\genericKey_i$ at index $i$ in a new output array; this is exactly the alignment task described in \secref{sec:background:doubly_oblivious}, and can be performed with an oblivious sort followed by reverse compaction, see \aligningAlg (\algoref{alg:align}).

After this new array is created for each batch, weaver $\weaver{\weaverIdx}$ computes a local histogram $\localHist_\weaverIdx$  by reading the count for each key in each batch and aggregating them into another output array. Due to the deterministic location of the key counts in each batch, this process is oblivious and requires a single counter in the trusted memory. 
 The histogram created locally by each weaver is broadcast to all other weavers, who aggregate and compute a global histogram \globalHist such that for $\keyIdx \in [1, \numKeys]$,  $\globalHist(\genericKey_i) \assign \sum\limits_{\weaverIdx = 1}^{\numWeaver} \localHist_{\weaverIdx}(\genericKey_i)$  .

\begin{algorithm}[th!]
\footnotesize
\caption{\histogramAlg: Oblivious local histogram creation\label{alg:histogram}}
\begin{algorithmic}[1]

\Require A list of \numRecsPerWeaver keys $\keyListPerWeaver$ drawn arbitrarily from the set $\intKeySet$ where $\setSize{\intKeySet} = \numKeys$
\Ensure A histogram \localHist of the key distribution in \keyListPerWeaver

\State Distribute \keyListPerWeaver into $\lceil\numRecsPerWeaver/\numKeys\rceil$ disjoint partitions $\keyListPerWeaverPartition{1}, \dots, \keyListPerWeaverPartition{\lceil\numRecsPerWeaver/\numKeys\rceil}$ 
\For{$i \in 1, \dots \lceil\numRecsPerWeaver/\numKeys\rceil$}
\State Initialize bins $\binn{0}{0}, \dots, \binn{\numKeys - 1}{0}$
\State $\keyListPerWeaverPartition{i} \assign \labellingAlg(\keyListPerWeaverPartition{i})$

\State $\addToBinFn(\binn{j}{0},a_j, 1, a_j.\binKeyLabel)$ for all $a_j \in  \keyListPerWeaverPartition{i}$

\State $\binn{0}{\ast}, \dots, \binn{\numKeys-1}{\ast} \assign \binandsumAlg(\binn{0}{0}, \dots, \binn{\numKeys-1}{0})$

\For{$t \in [0, \numKeys-1]$}
\State $\genericList[t+1] = \langle \binn{t}{\ast}.\binItemLabel[0], \binn{t}{\ast}.\binCntLabel[0] \rangle$
\EndFor
\State $\genericList^{\ast} \assign \aligningAlg(\genericList)$ 

\For{$\langle \genericKey_j, \mathsf{count}(j)\rangle \in \genericList^{\ast}$ }
\State Set $\localHist^{(i)}[j] = \mathsf{count}(j)$
\EndFor
\EndFor
\State \Return $\localHist[j] \assign \sum_{i=1}^{\lceil\numRecsPerWeaver/\numKeys\rceil} \localHist^{(i)}[j]$ for all $j \in [1, \numKeys]$
\end{algorithmic}
\end{algorithm}

\myparagraph{Cost analysis}
\histogramAlg (\algoref{alg:histogram}) is composed of three algorithms $\labellingAlg$, $\binandsumAlg$, and $\aligningAlg$, incurring the following cost:

\itemListStart
\item \labellingAlg has cost $\sortingCost(\numKeys)$ for labelling each batch. The rest of the steps involve a linear scan over the sorted list. The overall cost across all batches is $\bigO{\numRecs/\numKeys \cdot \sortingCost(\numKeys)}$. 
\item \binandsumAlg has $\bigO{\numKeys \log \numKeys}$ cost for each batch. Each invocation of $\countingAlg$ is a constant time operation because it involves reading a constant number of items from two bins and performing a pairwise comparison in trusted memory. The total cost across all batches is $\bigO{\numRecs \log \numKeys}$. 
\item \aligningAlg performs an oblivious sort, and an oblivious reverse compaction for each batch. The overall cost across all batches is $\numRecs/\numKeys \cdot (\sortingCost(\numKeys) + \compactionCost(\numKeys)) \in \bigO{\numRecs\cdot \polyfn(\log \numKeys)}$.
\itemListEnd

Broadcasting the local histograms to other weavers requires $\bigO{\numKeys}$ communication if it can be posted on a bulletin board e.g., the master node, or $\bigO{\numKeys \numWeaver \log \numWeaver}$ cost with an all-gather pattern~\cite{thakur2005optimization}. 
The oblivious bin-and-sum approach allows us to exploit thread-level parallel computations. According to the work-depth model~\cite{vishkin1985trade}, the algorithm requires $\bigO{\numKeys \log \numKeys}$ work for each batch with $\numKeys$ key-value pairs, but with only $\bigO{\log \numKeys}$ \emph{depth} -- the amount of computation that must be performed sequentially -- which matches the depth of typical (non-oblivious) parallel algorithms for counting, e.g., prefix sum~\cite{blelloch1990prefix}. In contrast, a linear scan for counting has $\bigO{\numKeys}$ depth. 


%

\revproofs{
\begin{theorem}
\label{thm:security_histogram}
The histogram creation algorithm \histogramAlg obliviously computes a local histogram from a set of key-value pairs without leaking information from memory access patterns, and with execution time that is independent of the key distribution. 
\end{theorem}

\ifpreprint

\begin{proof}
Recall that the adversary can observe the memory access patterns across all components of the memory hierarchy except the on-chip registers (\secref{sec:ThreatModel}). We show that the memory access patterns of \histogramAlg on an input $a$ of $\numRecsPerWeaver$ keys are independent of the key distribution of $a$. To achieve this, we prove the existence of a probabilistic polynomial-time simulator ${\sf Sim}$ that only uses $\numRecsPerWeaver$ and the publicly-known constant $\numKeys$ to generate memory access patterns indistinguishable from the ones generated by \histogramAlg.

\noindent\textbf{Real access patterns:} $\Access(\histogramAlg(a))$ is generated by the following steps:
\enumListStart
\item[1)] Distribute the keys of $a$ into $\lceil \numRecsPerWeaver/\numKeys \rceil$ partitions (Step 1).
\item[2)] For each partition, initialize $\numKeys$ bins and invoke \labellingAlg, which sorts the partition with \sortingAlg and performs a linear scan to assign a label to each key (Steps 3 - 4). Then, assign each key to its own bin (Step 5).
\item[3)] Run \binandsumAlg on the bins (Step 6). Each step of \binandsumAlg (line 4) reads two bins and writes two bins of fixed size, and the indices of these bins depend only on $\ell$ and $j$.
\item[4)] Place the key and count of each output bin sequentially in a list (Step 8). Then, invoke \aligningAlg (Step 9), which sorts the list with \sortingAlg, scans it to assign the expansion factors, and moves each count to the position of its key with \revCompactAlg.
\item[5)] Copy the $\numKeys$ counts of the partition, and finally add up the counts of all partitions (Steps 10 - 12).
\enumListEnd

\noindent\textbf{Simulated access patterns:} $\Access({\sf Sim}(\numRecsPerWeaver, \numKeys))$ is generated by the following steps, where ${\sf Sim}$ encrypts every block it writes with fresh randomness:
\enumListStart
\item[1)] Distribute $\numRecsPerWeaver$ dummy keys into $\lceil \numRecsPerWeaver/\numKeys \rceil$ partitions.
\item[2)] For each partition, initialize $\numKeys$ bins and invoke \labellingAlg on the dummy keys. Then, assign each dummy key to its own bin.
\item[3)] Invoke \binandsumAlg on the bins.
\item[4)] Place $\numKeys$ dummy entries sequentially in a list, and invoke \aligningAlg on the list.
\item[5)] Copy the $\numKeys$ dummy counts, and finally add up the dummy counts of all partitions.
\enumListEnd

\noindent\textbf{Indistinguishability:} The conditional checks in \labellingAlg (line 4) and \aligningAlg (lines 3 - 6) are performed inside the trusted memory. \thmref{thm:bit_reversed} shows that the bins will never overflow, and all bin-level operations in \binandsumAlg can be performed inside the trusted memory. Moreover, the access patterns of \sortingAlg and \revCompactAlg only depend on their input sizes~\cite{sasy2022fast}. Thus, ${\sf Sim}$ reads and writes the same sequence of addresses as \histogramAlg, and only the encrypted data blocks differ. Due to the IND-CPA security of the encryption scheme (\secref{sec:ThreatModel}),
\[
\Access(\histogramAlg(a)) \cappx \Access({\sf Sim}(\numRecsPerWeaver, \numKeys)).
\]
Since ${\sf Sim}$ does not depend on $a$, the same holds for any other input $b$ with $\numRecsPerWeaver$ keys. Hence, $\Access(\histogramAlg(a)) \cappx \Access(\histogramAlg(b))$, i.e., \histogramAlg is doubly oblivious (\secref{sec:background:doubly_oblivious}).

\noindent\textbf{Execution time:}  For each partition, the execution time of $\labellingAlg$ in Step 4, $\binandsumAlg$ in Step 6 and $\aligningAlg$ in Step 9 all depend on $\numKeys$, \emph{independent of the key distribution}. The number of partitions $\lceil \numRecsPerWeaver/\numKeys \rceil$ only depends on $\numRecsPerWeaver$ and the publicly-known constant $\numKeys$.
\end{proof}


\fi
}

\subsection{Phase 3: Balanced Allocation}
\label{sec:oblivious_allocation} 
%
Once all the weavers have the global histogram $\globalHist$, they allocate their key-value pairs to the reducers. Recall that to make the allocation oblivious, we need to solve \challengeReducedDistLabel. We describe the mechanism leveraged by \sys below and discuss later how it differs from \weave.

\myparagraph{Next-fit allocation}
Similar to \weave, \sys assumes that the most \emph{popular} key has $\maxKey \le  \frac{\scalingConst \cdot \numRecs}{\numReducers}$ ($\scalingConst \ge 1$) values. In this regime, the optimal allocation is achieved using the \emph{next-fit} strategy. Briefly, this process initializes a record counter $\reducerRecCtr{\reducerIdx}$ for each reducer $\reducer{\reducerIdx}$ in memory. Then, it sequentially scans the frequency for each key, $\genericKey_i$, from the histogram and assigns the key to the \emph{next} reducer $\reducer{\reducerIdx}$ that can accommodate all the values, i.e.,  $\reducerRecCtr{\reducerIdx} + \globalHist(\genericKey_i) \le \numRecsPerReducer$ (defined in \thmref{thm:weave_reducer}). The key-reducer assignment is tracked using an $\numReducers$-sized array stored in trusted memory, $\lastKeyArr$,  which stores the identity of the key with the \emph{largest} index among the real keys allocated to each reducer, or a dummy key if the reducer receives no real key. 

\revproofs{
\begin{theorem}[Restated from \cite{soleimani2025weave}]
\label{thm:weave_reducer}
For $\scalingConst \ge \frac{2\numReducers}{\numReducers+1}$, next-fit always succeeds in allocating $\numRecs$ key-value pairs with $\maxKey \le \frac{\scalingConst \cdot \numRecs}{\numReducers}$ to $\numReducers$ reducers, where values with the same key are co-located, if each reducer can accommodate at least $\numRecsPerReducer \assign \frac{\scalingConst \cdot \numRecs}{\numReducers}$ pairs.
\end{theorem}
}
\myparagraphnospace{Key Idea}
A crucial observation about the next-fit strategy is that the keys are automatically sorted by the reducer assignments: reducer $\reducer{1}$ will be assigned keys $\genericKey_{1}, \dots, \genericKey_{i}$, as long as $\sum\limits_{j = 1}^{i} \globalHist(\genericKey_{j}) \le \numRecsPerReducer$, then reducer $\reducer{2}$ will be assigned keys $\genericKey_{i+1}, \dots$, and so on. This ordering makes the allocation procedure extremely simple because the key assignments are already sorted and contiguous. As such, the set of keys assigned to each reducer can be tracked by storing the value of the \emph{last} assigned key in an array $\lastKeyArr$ with $\numReducers$ entries in the trusted memory, avoiding expensive memory-oblivious indexes (e.g., \cite{tinoco2023enigmap}) for lookup. \emph{Note that each weaver has the same view of the keys-to-reducer assignment, since this only depends on \globalHist.} 

\rev{
\myparagraph{Adding dummy values}
Once the keys-to-reducer assignments are decided, 
each weaver locally counts the number of real key-value pairs it has corresponding to the keys assigned to each reducer $\reducer{\reducerIdx}$. 
Specifically, these values are calculated using its local key histogram $\localHist$ (output of $\histogramAlg$), and stored in an $\numReducers$-sized array $\realCntArray$ such that $\realCntArray[\reducerIdx] \assign \sum\limits_{\keyIdx = \lastKeyArr[\reducerIdx-1]+1}^{ \lastKeyArr[\reducerIdx]} \localHist(\genericKey_\keyIdx)$ for $\reducerIdx \in [1, \numReducers]$. A sequential scan of \localHist suffices to create the array in trusted memory because $\lastKeyArr[\reducerIdx] > \lastKeyArr[\reducerIdx-1]$ and all keys in $(\lastKeyArr[\reducerIdx-1], \lastKeyArr[\reducerIdx]]$ must be assigned to reducer \reducer{\reducerIdx} by next-fit. 

Then, for each reducer, the weaver pads the communication with $\commWeaverToReducer - \realCntArray[\reducerIdx]$ dummy key-value pairs, with key $\lastKeyArr[\reducerIdx]$. 
$\commWeaverToReducer$ is derived from public parameters and signifies a probabilistic upper bound on the number of real key-value pairs that a weaver $\weaver{\weaverIdx}$ sends to $\reducer{\reducerIdx}$ for any $\weaverIdx \in [1, \numWeaver], \reducerIdx \in [1, \numReducers]$ (formally defined in \thmref{thm:reducer_slack}). \emph{Essentially, the communication from each weaver to each reducer is always padded to the worst case distribution.}

Once the dummy key-value pairs have been added, the weaver obliviously sorts the expanded list by their keys. Then, a sequential scan over the sorted list partitions the key-value pairs into $\numReducers$ partitions, with exactly $\commWeaverToReducer$ pairs allocated to each partition (including dummy pairs). The pairs in partition $\partition_{\reducerIdx}$ are sent to reducer $\reducer{\reducerIdx}$. The full protocol \allocationAlg is detailed in \algoref{alg:allocate}. 
}


\revproofs{
\begin{theorem}
\label{thm:reducer_slack}
    
    Let $\scalingConst \ge 2$ and $\secParam \ge \ln(\numWeaver \cdot \numReducers)$ be a statistical security parameter. Let $\commWeaverToReducer$ be the maximum number of real key-value pairs $\weaver{\weaverIdx}$ is required to send to $\reducer{\reducerIdx}$ for any $\weaverIdx \in [1, \numWeaver], \reducerIdx \in [1, \numReducers]$ after the next-fit allocation with $\numRecsPerReducer = \frac{\scalingConst \cdot \numRecs}{\numReducers}$ (\thmref{thm:weave_reducer}). Then,  $\commWeaverToReducer \le \frac{\numRecsPerReducer}{\numWeaver} + \slackParam(\secParam)$ for  $\slackParam(\secParam) \assign \slack$ with probability $\ge 1 - 2^{-\secParam}$.
\end{theorem}

\ifpreprint

\begin{proof}
Let $\reducerKeySet{\reducerIdx}$ be the set of keys assigned to reducer $\reducer{\reducerIdx}$. Denote by $N_{\reducerIdx}^{(R)} = \sum\limits_{\genericKey \in \reducerKeySet{\reducerIdx}}\globalHist(\genericKey)$ the number of real key-value pairs assigned to $\reducer{\reducerIdx}$. Since key-value pairs are uniformly distributed among the weavers (\secref{sec:record_distribution}), the number of real pairs $N_{\weaverIdx,\reducerIdx}^{(R)}$ that $\reducer{\reducerIdx}$ receives from $\weaver{\weaverIdx}$ is binomially distributed, i.e., $N_{\weaverIdx,\reducerIdx}^{(R)} \sim B(N_{\reducerIdx}^{(R)},1/\numWeaver)$. 
Let $Y \sim B(\numRecsPerReducer, 1/\numWeaver)$ be the binomial distribution with mean $\mu = \frac{\numRecsPerReducer}{\numWeaver}$, then 
$\prob{N_{\weaverIdx,\reducerIdx}^{(R)} > q} \le \prob{Y > q}$. This follows from the fact that $N_{\reducerIdx}^{(R)} \le \numRecsPerReducer = \frac{\alpha \numRecs}{\numReducers}$, since the next-fit always finds a successful allocation with reducer capacity $\numRecsPerReducer$ (\thmref{thm:weave_reducer}). Define $\sigma^2 = \mu(1 - 1/\numWeaver)$. Then due to Bernstein's inequality, $\prob{Y - \mu \ge t} \le \mathsf{exp}\left(\frac{-t^2}{2(\sigma^2 + t/3)}\right)$ for every $t > 0$. 
We apply this inequality with $t = \slackParam(\secParam) = \slack = 2\sqrt{\secParam\mu} + 2\secParam$ since $\mu = \frac{\numRecsPerReducer}{\numWeaver}$. The right-hand side is at most $\mathsf{exp}(-2\secParam)$ if $\frac{t^2}{2(\sigma^2 + t/3)} \ge 2\secParam$, i.e., if $t^2 \ge 4\secParam\sigma^2 + \frac{4\secParam}{3}t$. This holds because $t^2 = 4\secParam\mu + 8\secParam\sqrt{\secParam\mu} + 4\secParam^2$, whereas, using $\sigma^2 \le \mu$, $4\secParam\sigma^2 + \frac{4\secParam}{3}t \le 4\secParam\mu + \frac{8}{3}\secParam\sqrt{\secParam\mu} + \frac{8}{3}\secParam^2$. Hence, for every $\weaverIdx$ and $\reducerIdx$, $\prob{N_{\weaverIdx,\reducerIdx}^{(R)} > \frac{\numRecsPerReducer}{\numWeaver} + \slackParam(\secParam)} \le \prob{Y - \mu \ge \slackParam(\secParam)} \le \mathsf{exp}(-2\secParam)$.
Then, taking a union bound across all $\numWeaver$ weavers and $\numReducers$ reducers, the probability that $N_{\weaverIdx,\reducerIdx}^{(R)} > \frac{\numRecsPerReducer}{\numWeaver} + \slackParam(\secParam)$ for some $\weaverIdx, \reducerIdx$ is at most $\numWeaver \numReducers \cdot \mathsf{exp}(-2\secParam) \le \mathsf{exp}(-\secParam) \le 2^{-\secParam}$ since $\secParam \ge \ln(\numWeaver \cdot \numReducers)$. 
\end{proof}


\fi 
}

%

\begin{algorithm}[th!]
\footnotesize
\caption{\allocationAlg: Oblivious balanced allocation\label{alg:allocate}}
\begin{algorithmic}[1]

\Require{A list of \numRecsPerWeaver real pairs $\recordListPerWeaver$ at weaver $\weaver{\weaverIdx}$, with keys in $\intKeySet$ ($\setSize{\intKeySet} = \numKeys$); local histogram \localHist; global histogram \globalHist}; 
a security parameter $\secParam \ge \ln (\numWeaver \cdot \numReducers)$

\Ensure{A partitioning of \recordListPerWeaver and the added dummy pairs, $\partition_1, \dots, \partition_\numReducers$, where real pairs with the same key are in the same partition and each partition is of equal size. Returns real count values along with partitions.}

\State Init $\reducerRecCtr{1}, \dots \reducerRecCtr{\numReducers} \assign 0$, and $\realCntArray[1 \dots \numReducers] \assign 0$ in trusted memory

\State $\slackParam{\secParam} \assign \slack$; ~$\commWeaverToReducer \assign \frac{\numRecsPerReducer}{\numWeaver} + \slackParam(\secParam)$ \Comment{see \thmref{thm:reducer_slack}}
\State Init $\mathsf{LastKey}[1 \dots \numReducers]$ in trusted memory

\For{\textbf{$j \in 1 \dots \numReducers$}}
    \State $\mathsf{LastKey}[j] \assign \numKeys+j$ \Comment{Init with dummy keys for empty reducers}
\EndFor

\State \textbf{$j \assign 1$} \Comment{ Active bin pointer}
\For{$\keyIdx \in 1 \dots \numKeys$}
    \If{$\reducerRecCtr{j} + \globalHist(\genericKey_\keyIdx) > \numRecsPerReducer$}
        \State $j \assign j + 1$ \Comment{Move to next reducer}
    \EndIf
    
    \State $\reducerRecCtr{j} \assign \reducerRecCtr{j} + \globalHist(\genericKey_\keyIdx)$ \Comment{Track global reals}
    \State $\realCntArray[j] \assign \realCntArray[j] + \localHist(\genericKey_\keyIdx)$ \Comment{Track local reals}
    
    \If{\realCntArray[j] > \commWeaverToReducer}  \Comment{the allocation violates \thmref{thm:reducer_slack}}
    \State Abort and return error in allocation
    \EndIf
    \State \textbf{$\mathsf{LastKey}[j] \assign \genericKey_\keyIdx$} \Comment{ Track the largest real key assigned to $R_j$}
\EndFor

\For{$\reducerIdx \in 1 \dots \numReducers$}
    \State $\dummyCtrArr[\reducerIdx] \assign \commWeaverToReducer - \realCntArray[\reducerIdx]$ \Comment{\# dummy pairs we need for this reducer}
    
    \For{$d \in 1 \dots \dummyCtrArr[\reducerIdx]$}
        
            \State Append a dummy key-value pair with key $\assign \mathsf{LastKey}[\reducerIdx]$ to \recordListPerWeaver
    \EndFor
\EndFor

\State \textbf{$\recordListPerWeaver \assign \sortingAlg(\recordListPerWeaver)$} \Comment{Sort globally by keys (Reals + Dummies)}

\State \textbf{$\mathsf{LastKey}[0] \assign -\infty$} \Comment{Lower bound for the first reducer}

\For{each key-value pair $\mathsf{kv} \in \recordListPerWeaver$}
    \For{$\reducerIdx \in 1 \dots \numReducers$} 
        \If{$\mathsf{kv}.\mathsf{key} > \mathsf{LastKey}[\reducerIdx-1] \land \mathsf{kv}.\mathsf{key} \le \mathsf{LastKey}[\reducerIdx]$}
            \State add $\mathsf{kv}$ to $\partition_\reducerIdx$
        \EndIf
    \EndFor
\EndFor
\LComment{Number of real pairs sent by this weaver to each reducer}
\State Set $\realCntFromWeaver{\weaverIdx}{\reducerIdx} \assign \realCntArray[\reducerIdx]$ for all $\reducerIdx \in [1, \numReducers]$ 
\State \Return $\partition_1 \dots \partition_\numReducers$ and $\realCntFromWeaver{\weaverIdx}{1}, \dots, \realCntFromWeaver{\weaverIdx}{\numReducers}$

\end{algorithmic}
\end{algorithm}

\revproofs{
\begin{theorem}
\label{thm:security_allocation}
The balanced allocation procedure \allocationAlg obliviously distributes key-value pairs from $\numWeaver$ weavers to $\numReducers$ reducers without leaking information from memory access patterns, and produces identical communication volume and execution time across all weavers, independent of the key distribution. 
\end{theorem}

\ifpreprint
\begin{proof}
Due to \thmref{thm:weave_reducer} and \thmref{thm:reducer_slack} the \allocationAlg succeeds with probability at least $1 - 2^{-\secParam}$ (lines 12 - 13). At a weaver, the input $a$ of \allocationAlg consists of $\numRecsPerWeaver$ key-value pairs and the local and global histograms. We show that whenever \allocationAlg succeeds, its memory access patterns are independent of the key distribution of $a$. As in the proof of \thmref{thm:security_histogram}, we prove the existence of a probabilistic polynomial-time simulator ${\sf Sim}$ that only uses the public constants (\tblref{tab:notation}) and $\numRecsPerWeaver$, which is revealed by the random distribution in Phase 1 and does not depend on the keys (\secref{sec:record_distribution}).

\noindent\textbf{Real access patterns:} $\Access(\allocationAlg(a))$ is generated by the following steps:
\enumListStart
\item[1)] Scan the global and the local histograms sequentially to assign the keys to the reducers (lines 7 - 14).
\item[2)] Append $\numReducers \cdot \commWeaverToReducer - \numRecsPerWeaver$ dummy pairs to the $\numRecsPerWeaver$ real pairs (lines 15 - 18).
\item[3)] Sort the $\numReducers \cdot \commWeaverToReducer$ pairs by key with \sortingAlg (line 19).
\item[4)] Scan the sorted pairs and add each pair to the partition of its reducer (lines 21 - 24). Since the sorted list contains exactly $\commWeaverToReducer$ pairs (real + dummy) for each of $\reducer{1}, \ldots, \reducer{\numReducers}$ in this order, the $i$-th pair is always added to $P_{\lceil i/\commWeaverToReducer \rceil}$.
\enumListEnd

\noindent\textbf{Simulated access patterns:} $\Access({\sf Sim} \allowbreak (\numRecsPerWeaver))$ is generated by the following steps, where ${\sf Sim}$ computes $\commWeaverToReducer$ as in line 2 and encrypts every block it writes with fresh randomness:
\enumListStart
\item[1)] Scan two dummy histograms with $\numKeys$ entries sequentially.
\item[2)] Append $\numReducers \cdot \commWeaverToReducer - \numRecsPerWeaver$ dummy pairs to $\numRecsPerWeaver$ dummy pairs.
\item[3)] Sort the $\numReducers \cdot \commWeaverToReducer$ dummy pairs with \sortingAlg.
\item[4)] Scan the sorted pairs and add the $i$-th pair to $P_{\lceil i/\commWeaverToReducer \rceil}$.
\enumListEnd

\noindent\textbf{Indistinguishability:} The arrays $\mathsf{Ctr}$, $\mathsf{RealCnt}$ and $\mathsf{LastKey}$ are kept in trusted memory (lines 1 and 3), and the access patterns of \sortingAlg only depend on its input size~\cite{sasy2022fast}. Thus, ${\sf Sim}$ reads and writes the same sequence of addresses as \allocationAlg, and only the encrypted data blocks differ. Due to the IND-CPA security of the encryption scheme (\secref{sec:ThreatModel}),
\[
\Access(\allocationAlg(a)) \cappx \Access({\sf Sim}(\numRecsPerWeaver)).
\]
Since ${\sf Sim}$ does not depend on $a$, the same holds for any other input $b$ with $\numRecsPerWeaver$ key-value pairs on which \allocationAlg succeeds. Hence, $\Access(\allocationAlg(a)) \cappx \Access(\allocationAlg(b))$.

\noindent\textbf{Communication volume:}
Each weaver communicates to each reducer a fixed number of key-value pairs (real + dummy), \commWeaverToReducer, which as discussed above does not depend on the key distribution.

\noindent\textbf{Execution time:}
The execution time of \allocationAlg does not depend on the key distribution: the next-fit loop (lines 7 - 14) iterates over the $\numKeys$ keys (a public constant); the oblivious sort and the distribution steps process the $\numReducers \cdot \commWeaverToReducer$ combined real + dummy pairs.
 \end{proof}


\fi
}

\rev{
\myparagraph{Comparison against \weave's balanced allocation}
\weave fixes the total reducer allocations, \numRecsPerReducer, but the communication from each weaver to reducer is variable, as described in Remark~\ref{remark:weave_leak}. \sys modifies the process by fixing the pairwise weaver-to-reducer communication $\totalCntFromWeaver{\weaverIdx}{\reducerIdx} \assign \commWeaverToReducer$. This has two advantages. First, the process is faster and simpler because the amount of padding at each weaver only depends on its local view. Second, the security argument is more rigorous because the joint distribution across two phases of communication (mapper $\rightarrow$ weaver $\rightarrow$ reducer) is independent of the data:  $\prob{\totalCntAtWeaver{\weaverIdx} = X \land \totalCntFromWeaver{\weaverIdx}{\reducerIdx} = \commWeaverToReducer} = \prob{\totalCntAtWeaver{\weaverIdx} = X}$ for any arbitrary $X \in [0, \numRecs], \weaverIdx \in [1,\numWeaver], \reducerIdx \in [1,\numReducers]$; Here $\totalCntAtWeaver{\weaverIdx} \sim B(\numRecs, 1/\numWeaver)$ is the number of key-value pairs received by $\weaver{\weaverIdx}$ from the random distribution in Phase 1 (\secref{sec:record_distribution}) and is binomially distributed depending only on public parameters \numRecs and $\numWeaver$. 


The total communication of this phase is $\scalingConst \numRecs + \bigO{\sqrt{\secParam\numRecs}}$ (compared to $\scalingConst \numRecs$ in \weave) but the added communication is negligible in practice. For example, for the NY Taxi dataset with $1$B records (\secref{sec:eval}), the additional number of key-value pairs across all reducers for $\secParam = 40$ is $18.8$M, which is only $0.88\%$ more than \weave. 
}

\subsection{Phase 4: Reducer Computations}
\label{sec:ReducerJobs}
After receiving the key-value pairs from the weavers, the reducers implement their assigned tasks by leveraging doubly-oblivious algorithms. We detail the design of \emph{six} reducer tasks below.

\rev{
\myparagraph{Filtering dummies}
The reducers do not remove dummy pairs before processing, since otherwise their running time and output size would depend only on the number of real pairs (e.g., see \figref{fig:timing}). However, they compact the received key-value pairs (\dfnref{def:Compact}) to move the dummy pairs to the end. Then, the master node (or the client) drops the correct amount from the list returned by the reducers. If the job requires the reducers to aggregate based on a count, e.g., global median, they use the real count in the calculations.

}

\myparagraph{Global Sort}
The next-fit strategy in oblivious allocation assigns complete key groups in contiguous and ordered key ranges to successively indexed reducers.
Thus, each reducer only needs to execute a local oblivious sort using \sortingAlg that sorts the real items and moves the dummy items to the end before returning the results.

\newcommand{\tail}[1]{\ensuremath{\mathsf{tail}(#1)}\xspace}
\newcommand{\rank}[1]{\ensuremath{\mathsf{rank}(#1)}\xspace}
\newcommand{\size}[1]{\ensuremath{\mathsf{size}(#1)}\xspace}
\myparagraph{Per-key Median}
This task computes the median value for each key. 

\enumListStart

    \item \textbf{Global sort:} The master node creates a derived list: for each key-value pair $\langle \genericKey_i, \genericVal_i \rangle$, it creates an item $\genericKey_i || \genericVal_i$ where the key is the higher order bits and the values are the lower order bits. These derived values are sorted using an oblivious global sort (described above). The reducers receive pairs that are sorted by keys, and within each \emph{key-group}, the values are sorted.

    \item \textbf{Backward scan:} Each reducer sequentially scans the sorted list of key-value pairs assigned to it from Step 1 \emph{backward}, and for each slot containing $\genericKey || \genericVal$, stores alongside it a tag $\langle \genericKey, \genericVal, \tail{\genericVal}, \_, \_ \rangle $ where $\tail{\genericVal}$ is the number of values with $\genericKey$ as the higher order bits \emph{after} this value that was already encountered in the scan; this is tracked using a single counter in trusted memory as the keys are sorted. 

    \item \textbf{Forward scan:} Each reducer sequentially scans \emph{forward} the list derived in Step 2, and for each slot and tag 
    $\langle \genericKey, \genericVal, \tail{\genericVal}, \_, \_ \rangle $, computes: i) $\rank{\genericVal}$ is the number of values with $\genericKey$ as the higher order bits \emph{before} this value that was already encountered in the scan, and ii) $\size{\genericKey} = \rank{\genericVal}  + \tail{\genericVal} + 1$. If  $\rank{\genericVal} = \lfloor (\size{\genericKey}-1)/2 \rfloor$, then update the tag as $\langle \genericKey_j, \genericVal_j, \allowbreak \tail{\genericVal}, \rank{\genericVal}, \isReal = \tru \rangle $. Otherwise, update the tag as 
    $\langle \dummy, \dummy, \dummy, \dummy, \isReal = \fals \rangle $.

    \item \textbf{Compaction:} Each reducer runs \compactAlg on the tags, which moves the real keys and values to the front, and then emits the tags for the first \numKeys slots. (If $\numKeys$ is not known, then the reducer emits $\numRecsPerReducer$ values instead, where $\numRecsPerReducer$ is the number of key-value pairs assigned to it from the balanced allocation process). Then, the master node collects the $\numReducers \cdot \numKeys$ slots, discards the dummies, and yields one $\langle \genericKey, \genericVal = \mathsf{median}_\genericKey \rangle$ pair for each distinct key. 
\enumListEnd

\myparagraph{Inverted Index} The inverted index job constructs a mapping from each word to the corresponding list of document identifiers. However, dynamic posting-list construction introduces data-dependent heap allocations that may leak memory access patterns. In \sys, each reducer extracts $\langle \mathsf{Word}, \mathsf{DocID} \rangle$ pairs in a linear scan, groups identical words using \sortingAlg, and emits all pairs. The master reconstructs posting lists by scanning the outputs in reducer order.


\myparagraph{PageRank} PageRank iteratively updates each vertex's rank using contributions from its incoming neighbors. \sys adopts OPAQUE's oblivious sort-merge join~\cite{zheng2017opaque} with a minor modification. The join unions the vertex and edge tables and obliviously sorts them by the join key, placing vertex records before edge records with the same key (Stage 1). It then scans the partitions to carry the relevant vertex records across partition boundaries (Stages 2--3), and makes a linear pass over its records to match each edge with the vertex record for its join key (Stage 4). Finally, OPAQUE performs an oblivious sort to move dummy records to the end (Stage 5). \sys replaces this sort with a compaction (\secref{sec:background:doubly_oblivious}). We refer to \cite{zheng2017opaque} for more details.

\myparagraph{Histogram \& Global Median}
In \sys, the weavers invariably build a global histogram of the keys (\secref{sec:OHIST}) and as such the results from this phase can be directly returned as the output without any additional reducer computations\footnote{When $\numKeys$ is private (\secref{sec:sampling}), the reducers sort the keys (global), and return this list to the master who locally derives the per-key count using a sequential scan~\cite{li2023soda}.}. Similarly, the global median job finds the key-value pair that sits at the exact midpoint of the global dataset. \sys first performs the global sort described above. With the number of real key-value pairs of each reducer obtained from \allocationAlg, the master identifies the reducer containing the median and its local rank among real records, then broadcasts this information. Every reducer scans its records and returns one pair: the target reducer returns the median, while the others return dummies.

\newcommand{\samplingParam}{\ensuremath{\beta}\xspace}
\newcommand{\sampledKeyValuePairs}{\widetilde\genericList}
\newcommand{\histogramEstimate}{\ensuremath{\widetilde H}\xspace}

\rev{
\subsection{When Key Bounds Are Not Known}
\label{sec:sampling}
When a bound on the number of \revTwo{distinct} intermediate keys \numKeys is not public, setting $\numKeys = \numRecs$ makes the process expensive. In that case, \sys adopts  \weave's strategy of estimating the true histogram from an approximate one constructed from a randomly sampled subset of key-value pairs. 
Specifically, for a sampling parameter $\samplingParam \in (0,1)$.

\myparagraph{Phase 2: Histogram creation}
The weavers construct an estimate of the global histogram as follows:

\enumListStart
\item Each weaver $\weaver{\weaverIdx}$ randomly samples a subset 
$\sampledKeyValuePairs_{\weaverIdx} \subset \recordListPerWeaver$ of the key-value pairs received from Phase 1 (\secref{sec:record_distribution}) by scanning \recordListPerWeaver, and selecting each pair into $\sampledKeyValuePairs_{\weaverIdx}$ with probability $\samplingParam$. 
\item Each weaver $\weaver{\weaverIdx}$ runs steps 1 - 8 of \histogramAlg, i.e., excluding \aligningAlg with $\numKeys = |\sampledKeyValuePairs_{\weaverIdx}|$, producing an unordered histogram of the keys in $\sampledKeyValuePairs_{\weaverIdx}$ denoted by $\histogramEstimate_\weaverIdx$. The weaver broadcasts $\histogramEstimate_\weaverIdx$ to other weavers.
\item After receiving $\histogramEstimate_{\weaverIdx'}$ from all $\weaverIdx' \neq \weaverIdx$, each weaver $\weaver{\weaverIdx}$ concatenates all the received histograms into a single array and obliviously sorts the entries by the keys using $\sortingAlg$, sums the counts of equal keys in a linear scan, and multiplies the key counts by $1/\samplingParam$. This produces a global estimated histogram $\histogramEstimate$.
\enumListEnd

This process is oblivious because the random sampling in Step 1 is independent of the key distribution and so $|\sampledKeyValuePairs_{\weaverIdx}|$ does not reveal any information; Step 2 implements \histogramAlg with $\numKeys = |\sampledKeyValuePairs_{\weaverIdx}|$; Step 3 implements an oblivious sort on the concatenated histogram. Each weaver broadcasts $\histogramEstimate_\weaverIdx$ which has as many entries as  $|\sampledKeyValuePairs_{\weaverIdx}|$.


\myparagraph{Phase 3: Balanced Allocation}
This phase uses \histogramEstimate and is almost identical to \allocationAlg
except for three changes:

\enumListStart
\item If $\mathsf{LastKey}[\reducerIdx-1] = \genericKey$ and $\mathsf{LastKey}[\reducerIdx] = \genericKey'$ (lines 7 - 14), then all keys in range $(\genericKey, \genericKey']$ are implicitly assigned to reducer $\reducer{\reducerIdx}$.
\item The parameters for the next-fit are updated to account for approximation error: i) $\adjustedNumRecsPerReducer = \numRecsPerReducer + 2\epsilon$ (defined in \thmref{thm:slack_estimated}), ii) in line 2 of \allocationAlg, $\slackParamEst{\secParam} \assign \slackEst$ and $\commWeaverToReducerEst \assign \adjustedNumRecsPerReducer/\numWeaver + \slackParamEst{\secParam}$.
\item In line 11, the array $\realCntArray$ is created using a sequential scan over $\recordListPerWeaver$, where for each pair $\langle \genericKey_i, \genericVal_i\rangle$, the counter $\realCntArray[\reducerIdx]$ is incremented if $\genericKey_i \in (\mathsf{LastKey}[\reducerIdx-1], \mathsf{LastKey}[\reducerIdx]]$. $\realCntArray$ is in trusted memory and so the counter updates are oblivious. 

\enumListEnd



Obliviousness is guaranteed due to \thmref{thm:security_allocation} because the additional sequential scan to create $\realCntArray$ is oblivious by design.

\revproofs{
\begin{theorem}
\label{thm:slack_estimated}
    For $\secParam \ge 2$, $\samplingParam \ge (\numReducers+1) \cdot \frac{(\secParam + \ln \numRecs)}{\numRecs}$, $\adjustedNumRecsPerReducer \assign \numRecsPerReducer + 2\epsilon$, where $\reducerCapIncrease \in \bigO{\sqrt{\frac{\numRecs \cdot (\secParam + \log \numRecs)}{\samplingParam}}}$, $\slackParamEst{\secParam} \assign \slackEst$ and $\commWeaverToReducerEst \assign \adjustedNumRecsPerReducer/\numWeaver + \slackParamEst{\secParam}$, \allocationAlg using the estimated \histogramEstimate succeeds with probability $\ge 1 - 2^{-\secParam}$.
\end{theorem}

\ifpreprint

\begin{proof}
Let $\reducerKeySet{\reducerIdx}$ be the range of keys assigned to reducer $\reducer{\reducerIdx}$. Let $\trueCount(\reducerKeySet{\reducerIdx}) = \sum\limits_{\genericKey \in \reducerKeySet{\reducerIdx}} \globalHist(\genericKey)$ be the aggregated count of all the values associated with these keys in the true global histogram \globalHist.
Let $\sampleCount(\reducerKeySet{\reducerIdx}) = \sum\limits_{\genericKey \in \reducerKeySet{\reducerIdx} ~\land ~\genericKey \in \histogramEstimate} \histogramEstimate(\genericKey)$ be the corresponding (scaled) count in the sampled histogram $\histogramEstimate$. The number of values for the keys in  $\reducerKeySet{\reducerIdx}$ is uniformly sampled (across all weavers) with probability $\samplingParam$, and as such $\samplingParam \cdot \sampleCount(\reducerKeySet{\reducerIdx}) \sim B(\trueCount(\reducerKeySet{\reducerIdx}), \samplingParam)$ with mean $\samplingParam \cdot \trueCount(\reducerKeySet{\reducerIdx})$ and variance at most $\samplingParam \cdot \trueCount(\reducerKeySet{\reducerIdx})$.

We first show that, with high probability, the estimated count of every interval of keys is within $\epsilon$ of its true count. By an application of Bernstein's inequality for
$\epsilon = \sqrt{\frac{4 \numRecs \cdot (\secParam + \ln \numRecs)}{\samplingParam}} + \frac{2 (\secParam + \ln \numRecs)}{\samplingParam}$, $\prob{|\trueCount(\reducerKeySet{\reducerIdx}) - \sampleCount(\reducerKeySet{\reducerIdx}) | > \epsilon} \le 2\cdot\mathsf{exp}(-2(\secParam + \ln \numRecs))$. To see this, let $\theta \assign \secParam + \ln \numRecs$, so that $\samplingParam\epsilon = 2\sqrt{\theta \cdot \samplingParam\numRecs} + 2\theta$ is the deviation $t$ in the proof of \thmref{thm:reducer_slack} with $\secParam$ replaced by $\theta$ and $\mu$ by $\samplingParam\numRecs$, and $\samplingParam \cdot \sampleCount(\reducerKeySet{\reducerIdx})$ has variance at most $\samplingParam\numRecs$. Hence, the same calculation shows that $\samplingParam \cdot \sampleCount(\reducerKeySet{\reducerIdx})$ exceeds its mean $\samplingParam \cdot \trueCount(\reducerKeySet{\reducerIdx})$ by at least $\samplingParam\epsilon$ with probability at most $\mathsf{exp}(-2\theta)$, and the same holds for falling below it. Moreover, since $\samplingParam \ge (\numReducers+1) \cdot \theta/\numRecs$, the second term of $\epsilon$ satisfies $\frac{2\theta}{\samplingParam} \le \frac{2}{\sqrt{\numReducers+1}}\sqrt{\frac{\numRecs\theta}{\samplingParam}}$, i.e., it is at most the first term, and so $\epsilon \in \bigO{\sqrt{\frac{\numRecs \cdot (\secParam + \log \numRecs)}{\samplingParam}}}$ as stated in the theorem. This bound holds for a fixed interval, but the next-fit chooses the intervals $\reducerKeySet{\reducerIdx}$ after the sampling, so we need it for all intervals at once. By taking a union bound over the at most $\numRecs^2$ possible pairs of end points of the interval $\reducerKeySet{\reducerIdx}$, we establish that the probability that $|\trueCount(\reducerKeySet{\reducerIdx}) - \sampleCount(\reducerKeySet{\reducerIdx})| > \epsilon$ for some interval $\reducerKeySet{\reducerIdx}$ is at most $\numRecs^2 \cdot 2\,\mathsf{exp}(-2(\secParam + \ln \numRecs)) = 2\,\mathsf{exp}(-2\secParam)$, since $\mathsf{exp}(-2\ln \numRecs) = 1/\numRecs^2$; we assume in the rest of the proof that this does not happen. This implies that for any single key $\genericKey$,
$|\histogramEstimate(\genericKey) - \globalHist(\genericKey)| \le \epsilon$, because $\reducerKeySet{\reducerIdx} = \{\genericKey\}$ is also a valid interval and is included in the union bound.

Set $\adjustedNumRecsPerReducer = \frac{\scalingConst \numRecs}{\numReducers} + 2 \epsilon$ as the capacity of each reducer. Since the next-fit allocation uses the estimated counts, it compares the estimated loads with $P \assign \adjustedNumRecsPerReducer - \epsilon = \numRecsPerReducer + \epsilon$, which leaves $\epsilon$ for the estimation error. Due to the next-fit allocation, a new reducer $\reducer{\reducerIdx+1}$ is used when the (estimated) number of values assigned to $\reducer{\reducerIdx}$, denoted by its load $L(\reducer{\reducerIdx})$, plus the estimated number of values corresponding to a new key, say $\histogramEstimate(\genericKey')$, exceeds $P$.
In that case, the values corresponding to $\genericKey'$ are assigned to $\reducer{\reducerIdx+1}$. This implies  $L(\reducer{\reducerIdx}) + L(\reducer{\reducerIdx+1}) > P$. Now towards a contradiction, assume that $\numReducers+1$ reducers are required by the next-fit allocation to assign all the real $\numRecs$ key-value pairs, and split the reducers into disjoint pairs $(\reducer{1}, \reducer{2}), (\reducer{3}, \reducer{4}), \dots$. There are $\lfloor (\numReducers+1)/2 \rfloor$ such pairs, and for each pair then, $L(\reducer{\reducerIdx}) + L(\reducer{\reducerIdx+1}) > P$. But this implies $\sum_{\genericKey} \histogramEstimate(\genericKey) \ge \sum\limits_{\reducerIdx \in [1, \numReducers+1]} L(\reducer{\reducerIdx}) > \lfloor \frac{\numReducers+1}{2} \rfloor \cdot P \ge \frac{\numReducers}{2} \numRecsPerReducer + \epsilon \ge \numRecs + \epsilon$, as $\scalingConst \ge 2$ (\thmref{thm:reducer_slack}), which contradicts the fact that the estimated total $\sum_{\genericKey} \histogramEstimate(\genericKey)$ is at most $\numRecs + \epsilon$, since the interval of all keys is also included in the union bound. Note also that under the assumption that $\maxKey \le  \frac{\scalingConst \numRecs}{\numReducers}$, $\histogramEstimate(\genericKey) \le \maxKey + \epsilon \le P$ for all keys, and so all values corresponding to a specific key can be assigned to the same reducer.

Finally we show that \allocationAlg does not abort. Each reducer $\reducer{\reducerIdx}$ has estimated load $\sampleCount(\reducerKeySet{\reducerIdx}) \le P$, and so it is assigned $\trueCount(\reducerKeySet{\reducerIdx}) \le P + \epsilon = \adjustedNumRecsPerReducer$ real key-value pairs. Since the sampling is independent of the random distribution of key-value pairs to the weavers (\secref{sec:record_distribution}), the proof of \thmref{thm:reducer_slack} with $\numRecsPerReducer$ replaced by $\adjustedNumRecsPerReducer$ shows that some $\weaver{\weaverIdx}$ has to send more than $\commWeaverToReducerEst$ real pairs to some $\reducer{\reducerIdx}$ with probability at most $\numWeaver\numReducers \cdot \mathsf{exp}(-2\secParam) \le \mathsf{exp}(-\secParam)$, as \allocationAlg requires $\secParam \ge \ln(\numWeaver \cdot \numReducers)$. Together with the probability $2\,\mathsf{exp}(-2\secParam)$ that the estimate is inaccurate, \allocationAlg fails with probability at most $2\,\mathsf{exp}(-2\secParam) + \mathsf{exp}(-\secParam) \le 2^{-\secParam}$ for $\secParam \ge 2$.
\end{proof}


\fi
}

\myparagraphnospace{Cost of estimation}
The approximation error from the estimated histogram is counteracted by increasing the number of pairs processed by each reducer by an additive factor $\adjustedNumRecsPerReducer - \numRecsPerReducer = 2\epsilon$, and total communication by a factor of $2\numReducers \cdot \epsilon$. Both are negligible in practice. For example, for 1 billion records, with $\samplingParam = 0.01$, the increases in reducer capacity and communication are both below $5\%$.  
}

\section{Evaluation}
\label{sec:eval}

\begin{figure}[t!]
    \centering
    \includegraphics[width=\linewidth]{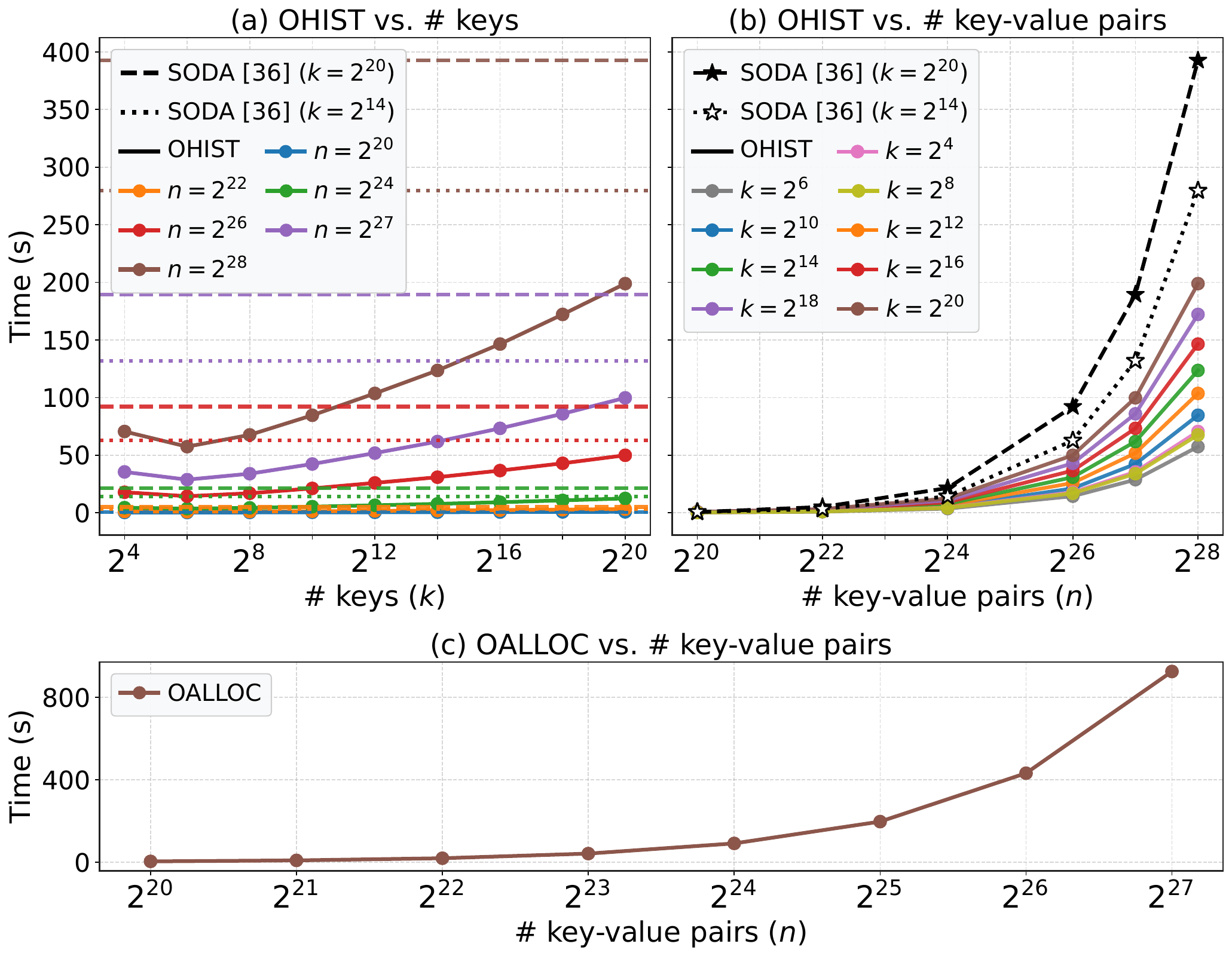}\par
    \vspace{-0.3cm}
    \caption{\small Micro-benchmarks: CPU time of (a) \histogramAlg vs.\ the number of \revTwo{distinct} intermediate keys, (b) \histogramAlg vs.\ the number of key-value pairs, and (c) \allocationAlg vs.\ the number of key-value pairs.}
    \label{fig:microbenchmarks}

\end{figure}

\myparagraph{Implementation}
%
We have integrated \sys with Apache Spark \cite{2016spark}. \sys is implemented in Scala with roughly 4,000 lines of code, including about 1,000 lines of core implementation. \sys replaces Spark's default shuffle implementation with three oblivious shuffle phases: random distribution (\secref{sec:record_distribution}), oblivious histogram creation (\secref{sec:OHIST}), and oblivious balanced allocation (\secref{sec:oblivious_allocation}). \sys runs on Intel SGX under the Gramine LibOS \cite{gramine_repo,graphene_sgx}. \ifpreprint Our implementation is available at \cite{code_repo}. \fi




\myparagraph{Setup}
We conducted experiments on a \rev{nine-node physical cluster on Chameleon Cloud \cite{chameleon_cloud_traces}, with one master and eight worker nodes}. Each node is equipped with an Intel(R) Xeon(R) Platinum 8380 CPU @ 2.30GHz and 128GB of EPC memory. \rev{We run one, two, or four Spark workers on each worker node, resulting in clusters with 8, 16, and 32 total workers, respectively.} Each Spark worker runs in a separate SGX enclave with 32GB of EPC memory. All benchmarks were performed under Gramine LibOS with Intel SGX protection.

\myparagraph{Datasets \& workloads}
%
We evaluated \sys using three public datasets:  the Enron Email dataset  \cite{enron}, a corpus of corporate email records; the NY Taxi dataset \cite{nyc_taxi_2015}, comprising real-world taxi trip records; and the Pokec Network dataset \cite{Pokec}, a large-scale social network graph. \tblref{tab:datasets} summarizes the datasets and workloads. \rev{For the NY Taxi dataset, the keys are pickup locations, and since this is fixed (and publicly known), we use \histogramAlg (\secref{sec:OHIST}) for computing the histogram in Phase 2. For the Enron Email and Pokec datasets, the keys are words in emails, and nodes in the social network graph, respectively. Thus, for these two datasets, all experiments are performed with the sampling technique (\secref{sec:sampling}) with $\beta=0.01$}. 


\myparagraph{Baselines}
We compared \sys against three baselines:
(i) native Spark without any network or memory obliviousness guarantees,
(ii) \weave~\cite{soleimani2025weave} and
(iii) OPAQUE~\cite{zheng2017opaque}. OPAQUE assumes that there is a  \emph{trusted oblivious memory} (OM) beyond the on-chip registers, which is not available on commercial TEEs without hardware modifications~\cite{costan2016sanctum,liu2015ghostrider}. To make their implementation consistent with our threat model, we replace the non-oblivious operations in the OM with existing doubly-oblivious counterparts (\secref{sec:background:doubly_oblivious}). We run each workload on clusters with 8, 16, and 32 workers;  the value of $\scalingConst = 2$ for both \sys and \weave~\cite{soleimani2025weave}.

\begin{table}[ht]
\centering
\footnotesize
\setlength{\tabcolsep}{2pt}
\newcommand{\tabcheck}{\smash{\scalebox{0.8}{\checkmark}}}
\caption{Evaluated datasets and workloads}
\vspace{-0.1cm}
\label{tab:datasets}
\begin{tabular*}{\columnwidth}{@{\extracolsep{\fill}}lrrccccc@{}}
\toprule
\textbf{Dataset} & \textbf{Rec.} & \textbf{Keys}
& \textbf{Hist.} & \textbf{Sort} & \textbf{Median}
& \textbf{InvIdx} & \textbf{PageRank} \\
\midrule
Enron Email
& \rev{133.4M}
& \rev{580.5K}
& \tabcheck & \tabcheck & Global & \tabcheck & -- \\

NY Taxi \rev{1.5 yr}
& \rev{134.2M}
& \rev{265}
& \tabcheck & \tabcheck & Per-key & \tabcheck & -- \\

NY Taxi \rev{11.5 yr}
& \rev{1.07B}
& \rev{265}
& \tabcheck & \tabcheck & Per-key & \tabcheck & -- \\

Pokec Network
& \rev{30.6M}
& \rev{1.4M}
& -- & -- & -- & -- & \tabcheck \\
\bottomrule
\end{tabular*}
\vspace{-0.2cm}
\end{table}


\subsection{Micro Benchmark}
\label{sec:MicroBenchmark}
\myparagraph{Histogram creation}
\figref{fig:microbenchmarks}a--b shows the cost of obliviously creating the histogram using \histogramAlg(\secref{sec:OHIST}), which has a complexity of $\bigO{\numRecs \log^2 \numKeys}$ when bitonic sort is used as a building block. For up to $2^{28}$ values, \histogramAlg takes less than $200$ seconds, 
\rev{and outperforms SODA's \sortCountAlg~\cite{li2023soda} for up to $2^{20}$ keys and $2^{28}$ values.}




\myparagraph{Oblivious allocation}
%
\figref{fig:microbenchmarks}c shows the CPU time for oblivious allocation. The main cost in \allocationAlg is the oblivious sort; the rest of the steps can be performed with a sequential scan. As expected, we observe a log-linear relation with the number of values. For a million key-value pairs, the process takes roughly 4 seconds. 


\begin{figure*}[t]
    \centering
    \includegraphics[width=\textwidth]{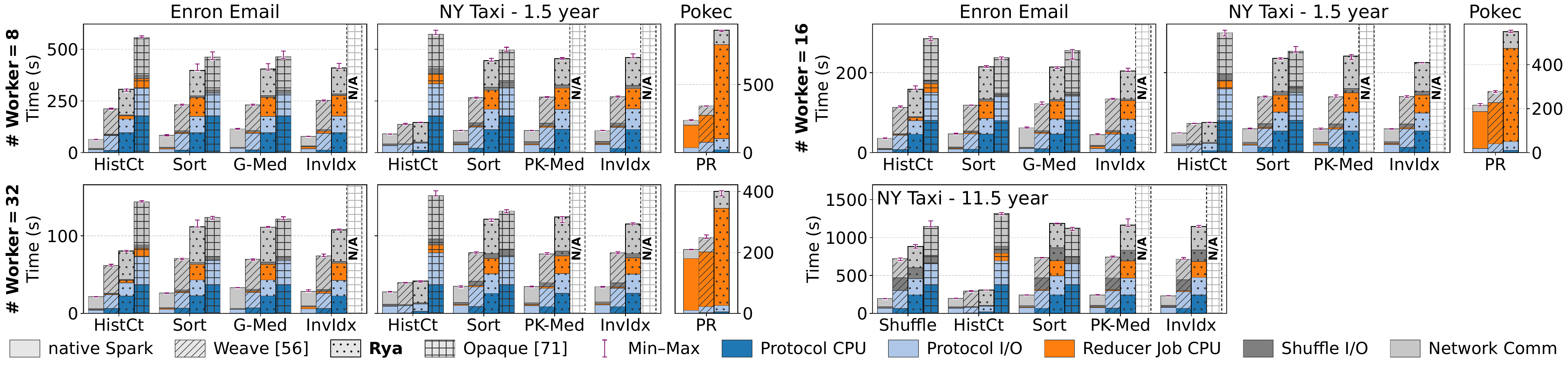}\par
    \vspace{-0.3cm}
    \caption{\small End-to-end MapReduce jobs (G-Med: global median; PK-Med: per-key median; PR: PageRank). The lower-right panel shows the shuffle and the four MapReduce jobs on NY Taxi - 11.5 year (1.07B records) with 32 workers. N/A: the job is not supported by OPAQUE.}
    \label{fig:e2e_jobs}
\end{figure*}

\begin{figure}[t!]
    \centering
    \includegraphics[width=\linewidth]{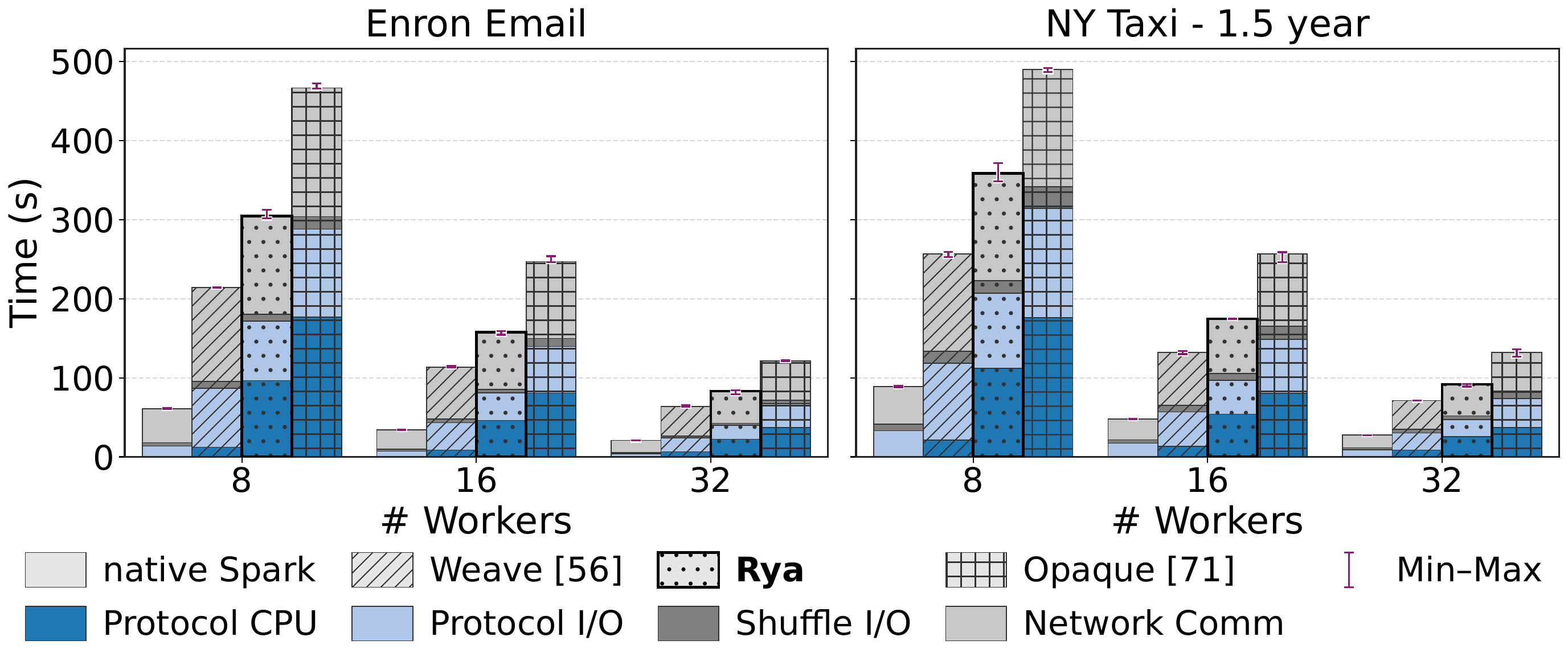}\par
    \vspace{-0.3cm}
    \caption{\small \mapReduce shuffle vs. \# of workers}
    \label{fig:e2e_shuffle}
\end{figure}

\begin{figure}[t!]
    \centering
    \includegraphics[width=\linewidth]{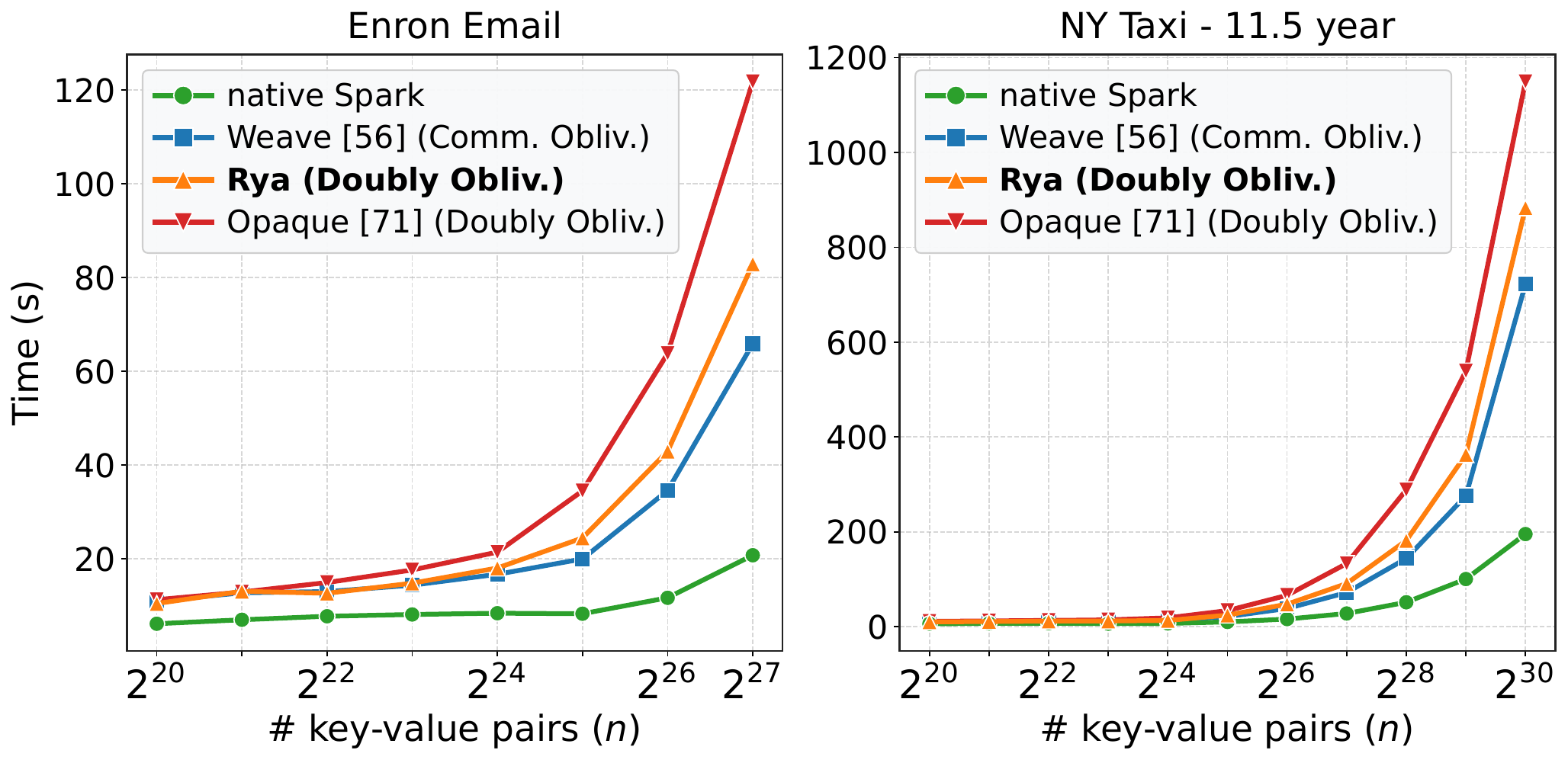}\par
    \vspace{-0.3cm}
    \caption{\small \mapReduce shuffle vs. \# of values}
    \label{fig:e2e_shuffle_vs_n}
\end{figure}

\begin{figure}[t]
    \centering
    \includegraphics[width=\linewidth]{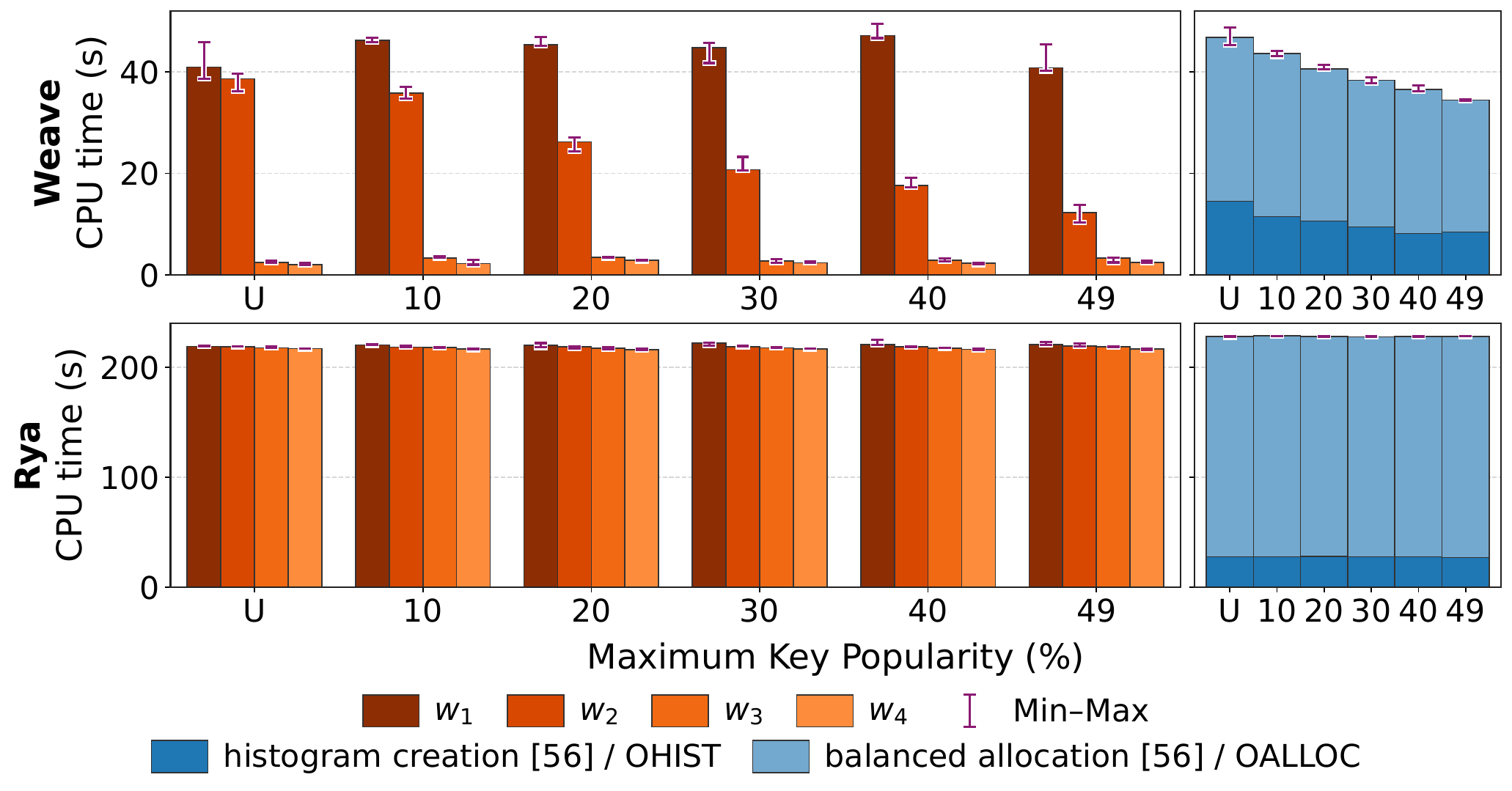}\par
    \vspace{-0.3cm}
    \caption{\small Per-worker CPU time vs.\ maximum key popularity (U: uniform key distribution). Left: reducer time of four workers, sorted by CPU time ($w_1$ to $w_4$). Right: protocol steps of the median worker.}
    \label{fig:timing}
\end{figure}

\subsection{End-to-End MapReduce Benchmarks}
\label{sec:e2e_benchmarks}

\myparagraph{Comparison against \weave}
For the shuffle phase (\figref{fig:e2e_shuffle}) (Phase 1 - Phase 3), \sys incurs a modest performance overhead of $1.3$--$1.4\times$ compared to \weave. Furthermore, \figref{fig:e2e_shuffle_vs_n} demonstrates that \sys maintains the same scalability trend as \weave as the number of intermediate key-value pairs increases, suggesting that \sys's doubly oblivious algorithms incur only a constant-factor overhead. When evaluating the entire pipeline with 8, 16, and 32 workers (\figref{fig:e2e_jobs}) -- incorporating both the oblivious shuffle and the doubly oblivious reducer tasks -- \sys is less than $1.8\times$ slower than \weave for all tasks except for PageRank. For the iterative graph workload, \sys is $1.6$--$2.6\times$ slower. The slowdown compared to \weave is expected due to the overheads from the doubly-oblivious computations in \sys. Importantly, the performance gap narrows as number of workers increase, since the additional compute can be effectively distributed.


\rev{
\myparagraph{Comparison against OPAQUE}
Compared to \sys, OPAQUE's shuffle step is $1.3$--$1.6\times$ slower (\figsref{fig:e2e_shuffle}{fig:e2e_shuffle_vs_n}). This is because the column sort in OPAQUE requires each worker to perform four local oblivious sorts and four network shuffles to move records between the columns.  As such, OPAQUE communicates about $5\numRecs$ records, while \sys communicates roughly $3\numRecs$ records for $\scalingConst = 2$: $\numRecs$ during random distribution and $\sim\scalingConst\numRecs + \bigO{\sqrt \secParam\numRecs}$ during \allocationAlg. Also, each worker in \sys only performs a single oblivious sort during the shuffle phase (\histogramAlg + \allocationAlg); the reduced communication and computation contribute to \sys being faster than OPAQUE for the shuffle. 



For end-to-end tasks, OPAQUE is 1.8--4.3$\times$ slower for Histogram (\figref{fig:e2e_jobs}). For global sort and median, column sort in OPAQUE leaves the data sorted, whereas each \sys reducer performs one additional local oblivious sort. The cheaper shuffle of \sys offsets the cost of this oblivious sort, and the two systems perform similarly for both jobs, where OPAQUE takes 0.95--1.19$\times$ the time of \sys (see \figref{fig:e2e_jobs}). OPAQUE does not support inverted index and per-key median.
}

\myparagraph{Comparison against native Spark}
\sys and \weave communicate roughly $3\numRecs$ values over the end-to-end execution. Because TEE communication and network I/O entail encryption/decryption and data serialization, the I/O time of \weave and \sys (the light blue and grey segments in \figref{fig:e2e_shuffle}) is $3.7$--$4.6\times$ that of native Spark on the Enron dataset and $2.3$--$2.7\times$ on the NY Taxi dataset. On NY Taxi 11.5 yr ($8\times$ more records, \figref{fig:e2e_jobs}), this gap grows to $4.1$--$4.7\times$: I/O stays at $42$--$44\%$ of the shuffle time of native Spark, but grows from $29\%$ to $41\%$ for \sys and from $37\%$ to $56\%$ for \weave.

\rev{
\myparagraph{Execution time}
We measured the per-step time of \sys (and \weave) 
when computing per-key medians with four workers. Different key distributions were simulated by varying the fraction of pairs corresponding to the \emph{most popular key} from uniform (U in Fig.~\ref{fig:timing}) to 49\%, while keeping the distribution of the other keys random. Fig.~\ref{fig:timing} (right) shows the median of the four weavers. \weave's time varies with the key distribution: histogram time drops from 14.5\,s (uniform) to 8.5\,s (49\%), and balanced allocation from 32.3\,s to 26.0\,s, since HashMap operations are faster when many pairs share a key. \sys's per-step times are independent of the distribution. 




Fig.~\ref{fig:timing} (left) sorts reducers by CPU time ($w_1$ to $w_4$). In \weave, $w_2$ receives the popular key, and its time drops from 35.9\,s at 10\% popularity to 12.3\,s at 49\%. This is because when the maximum key popularity is at $49\%$, $w_2$ almost exclusively receives values corresponding to this key. \weave's reducer groups pairs by keys in a HashMap and computes one median per key; since $w_2$ has fewer distinct keys to process, it needs less CPU time. In contrast,  every \sys reducer processes all pairs (real + dummy) with identical operations, taking almost the same time.}

\section{Conclusion}
We presented \sys, a doubly oblivious framework for data analytics on TEE-enabled infrastructures that supports non-associative workloads. \sys provides strong security guarantees against adversaries that monitor communication patterns, memory access patterns and execution time. Its algorithms are asymptotically efficient, and benchmarks show that \sys is only $1.3$--$2.6\times$ slower than the insecure baseline for typical \mapReduce workloads on real datasets. Since I/O dominates \sys's overhead over native Spark, future work will explore reducing communication volume between workers.

\appendix

\bibliographystyle{ACM-Reference-Format}
\bibliography{bib.bib}



\end{document}